\pdfoutput=1
\documentclass[journal]{IEEEtran}
\usepackage[T1]{fontenc}
\usepackage{tgtermes}

\usepackage{amsmath,amssymb}
\usepackage{graphicx,booktabs,array,url,cite}
\usepackage[hidelinks]{hyperref}
\usepackage{pdfpages}

\newcommand{\HsevenDetAll}{149}
\newcommand{\HsevenOverAll}{150}

\newcommand{\HsevenVaryFA}{21}

\newcommand{\HoneTrials}{90}
\newcommand{\HoneInjected}{4\,500}

\newcommand{\HoneHonest}{40\,500}

\newcommand{\HoneFragments}{2}

\newcommand{\HtwoTrials}{90}

\newcommand{\HtwoAttempts}{92}

\newcommand{\HfiveTableRows}{raw, flash & 23 & 23 & 29 & 0.36 & 65\,580 & 0 \\ raw, RAM & 20 & 20 & 27 & 0.31 & 65\,580 & 65\,536 \\ coded, all bands & 44 & 47 & 57 & 0.69 & 24\,764 & 0 \\ coded, C0 and C1 & 44 & 47 & 57 & 0.69 & 3\,176 & 0 \\ coded audit & 81 & 85 & 105 & 1.27 & 24\,851 & 1 \\}

\newcommand{\HfiveRawCycles}{23}

\newcommand{\HfiveCodedCycles}{44}
\newcommand{\HfiveCodedMicros}{0.69}

\newcommand{\HfiveAuditCycles}{81}
\newcommand{\HfiveAuditMicros}{1.27}

\newcommand{\HfiveWorstCycles}{105}
\newcommand{\HfiveWorstMicros}{1.64}

\newcommand{\HfiveFlashAll}{24\,764}
\newcommand{\HfiveFlashSafety}{3\,176}

\newcommand{\HfiveBaselineCycles}{9}

\newcommand{\HnineTrials}{330}
\newcommand{\HninePerArm}{30}

\newcommand{\HnineSourcePerTrial}{1\,680}
\newcommand{\HnineChanged}{768}
\newcommand{\HnineRollTrials}{60}

\newcommand{\HnineRollSafetyDelivered}{58\,020}

\newcommand{\HnineGapCzeroIdent}{55.9}

\newcommand{\HnineGapCzeroPart}{55.0}

\newcommand{\HnineMatchPart}{312}

\newcommand{\HnineMatchUser}{311}

\newcommand{\HnineMatchNone}{311}
\newcommand{\HnineGapDiffCzeroPart}{$-$0.89}
\newcommand{\HnineGapDiffCzeroPartLow}{$-$1.42}
\newcommand{\HnineGapDiffCzeroPartHigh}{$-$0.41}
\newcommand{\HnineGapDiffConePart}{$-$0.86}
\newcommand{\HnineGapDiffConePartLow}{$-$1.26}
\newcommand{\HnineGapDiffConePartHigh}{$-$0.43}

\newcommand{\HnineNoneCfivePerTrial}{120}

\newcommand{\HnineSkewDetected}{8\,550}

\newcommand{\HnineExecDetected}{55\,890}

\newcommand{\HnineExecTrials}{120}
\newcommand{\HnineSkewTrials}{60}
\newcommand{\HnineChecked}{340\,890}
\newcommand{\HnineConsistent}{274\,260}

\newcommand{\HnineEndRecordIds}{60}

\newcommand{\HnineDiscardedText}{no attempt failed them.}
\newcommand{\HnineMissedText}{no violation}
\newcommand{\HnineFalseText}{no flag}
\newcommand{\HnineVerdictText}{None of the refuting outcomes occurred.}
\newcommand{\HnineNoneReportMedian}{75}
\newcommand{\HnineIdentCfivePerTrial}{195}

\newcommand{\HnineRolloutRows}{Same policy on both sides & none & 100 & 195 & 55.9 & none \\ Fingerprints, partition names & C5 & 100 & 0 & 55.0 & C5 refused \\ Fingerprints, user data & C5 & 100 & 0 & 54.6 & C5 refused \\ Whole-policy identifier & all & 0 & 0 & -- & all refused \\ None (RxO only) & none & 100 & 120 & 55.6 & none \\}
\newcommand{\HnineCheckRows}{None & 0 & 0 & 0 & 0 \\ Outdated table, current fingerprints & 2\,250 & 2\,250 & 0 & 0 \\ Two corrupted entries & 6\,300 & 6\,300 & 0 & 0 \\ Redundant copies not sent & 12\,600 & 0 & 12\,600 & 0 \\ Best effort in place of reliable & 27\,900 & 0 & 27\,900 & 0 \\ Downsampling not applied & 11\,940 & 0 & 11\,940 & 0 \\ Undeclared drops & 3\,450 & 0 & 3\,450 & 0 \\}

\newcommand{\HnineCarrierDelivered}{29\,010}
\newcommand{\HnineWithViolation}{66\,630}

\newcommand{\HnineEntriesUsed}{19}

\newcommand{\HnineLatentPerArm}{34\,860}
\newcommand{\HnineLatentViolations}{40\,500}
\newcommand{\HnineReplayFlags}{16\,050}
\newcommand{\HnineReplayHeldMax}{600}
\newcommand{\HnineReplayStreams}{1\,140}
\newcommand{\HnineReplayBothWriters}{480}
\newcommand{\HnineReplayRedMedian}{50}

\newcommand{\HnineReplayRedMax}{72}
\newcommand{\HnineReplayOmitMedian}{86}

\newcommand{\HnineReplayOmitMax}{804}

\newcommand{\HtenPerArm}{30}

\newcommand{\HtenCopies}{2\,062}

\newcommand{\HtenTxDiff}{25\,967}

\newcommand{\HtenTxDiffPct}{1.1}
\newcommand{\HtenTxPerCopy}{12.6}

\newcommand{\HtenConCpuDiff}{248}

\newcommand{\HtenConCpuPct}{12.1}

\newcommand{\HtenTableRows}{Bytes to the consumer (kB) & 2\,279.2 & 2\,305.1 & 26.0 (25.9 to 26.0)\\
Bytes to the publisher (kB) & 73.0 & 73.4 & 0.3 (0.3 to 0.4)\\
Publisher processor time (ms) & 2\,983 & 2\,999 & 15 ($-$1 to 22)\\
Consumer processor time (ms) & 2\,056 & 2\,300 & 248 (220 to 264)\\
Publisher peak memory (kB) & 98\,558 & 98\,382 & $-$194 ($-$236 to $-$144)\\
Consumer peak memory (kB) & 40\,498 & 40\,784 & 292 (258 to 432)\\}

\newcommand{\system}{DDS-PA}
\begin{document}
\title{Auditable QoS Adaptation for IoT Publish/Subscribe}
\author{Nurzaman~Ahmed and Nadia~Shakoor%
\thanks{This work has been submitted to the IEEE for possible publication. Copyright may be transferred without notice, after which this version may no longer be accessible.}%
\thanks{The authors are with the Donald Danforth Plant Science Center, 975 North Warson Road, St.~Louis, MO 63132 USA (e-mail: nahmed@danforthcenter.org, nshakoor@danforthcenter.org).}%
\thanks{Corresponding author: Nadia Shakoor.}}

\markboth{Preprint Submitted to the IEEE Internet of Things Journal}%
{Ahmed and Shakoor: Auditable QoS Adaptation for IoT Publish/Subscribe}
\maketitle
\begin{abstract}
Internet of Things devices send samples less often, repeat them, or drop them as link quality changes. The Data Distribution Service (DDS) matches endpoints on declared quality-of-service (QoS) settings, which do not show whether endpoints share adaptation rules or whether a sender follows them. We present policy-auditable DDS (DDS-PA), in which endpoints share a finite table that maps a sample descriptor and a link tier to a treatment. Fingerprints of its eight criticality bands travel in DDS partition names, so stock matching refuses only bands whose rules differ. Each sample reports its treatment, and the receiver checks the report against its own table and the observable treatment against the report. In \HnineTrials{} trials on two embedded computers over an unimpaired link, a policy difference in one band left the others delivering all \HnineCarrierDelivered{} transmitted samples. A whole-policy identifier refused every band, and QoS matching alone delivered the changed band silently. The report check flagged all \HnineSkewDetected{} decisions made with outdated or corrupted tables that agreement had accepted, and the treatment check flagged all \HnineExecDetected{} violations from four injected execution faults. Neither raised a false alarm on \HnineConsistent{} samples without a violation. In a separate matched-workload experiment with partition names in both builds, the report and the checks added \HtenTxDiffPct{}\,\% to publisher-to-consumer traffic and \HtenConCpuPct{}\,\% to consumer processor time. On a 64-MHz Cortex-M4, the report check took a median of \HfiveAuditCycles{} cycles. The checks do not cover queue order or aggregation and cannot tell path loss from a sender's omission.
\end{abstract}
\section{Introduction}
\IEEEPARstart{I}{nternet} of Things (IoT) systems connect sensors, actuators, and controllers over links whose quality changes~\cite{alfuqaha,zhangmw}. Robots and other embodied artificial intelligence (AI) systems, which sense, decide, and act in the physical world~\cite{liuembodied}, are a demanding case. A field robot streams camera frames to an edge or cloud computer~\cite{fogros}, takes commands from a controller, and reports telemetry to an operator. When a link degrades, the sender adapts by sending each command more than once, sending telemetry less often~\cite{kahraman}, or dropping camera frames. These rules decide what the receiver sees, so the receiver needs the same rules to interpret it. A gap in a telemetry stream is harmless if the rules call for it and a fault if they do not.

Middleware hides the differences among IoT devices and networks from applications~\cite{razzaque,ngu}, and its publish/subscribe form decouples senders from receivers~\cite{eugster}. The Data Distribution Service (DDS) is the publish/subscribe standard beneath the Robot Operating System (ROS~2) and many robotic and automotive systems~\cite{macenski,gambo}. In DDS, each writer offers quality-of-service (QoS) settings such as reliability and deadline, each reader requests them, and the middleware matches a pair when the offer satisfies the request~\cite{omgdds}. The standard defines more than 20 such policies, and recent work formalizes them and checks their combinations before deployment~\cite{alaerjan,leeqos}. This request--offered (RxO) matching covers endpoint settings, but it is silent about the application rules that decide what to send less often, repeat, or drop. Two endpoints with different rule versions declare the same settings and match, and afterward nothing tells the receiver whether the sender followed its rules.

Three faults can follow, each of them possible in an honest sender. First, \emph{policies differ} when an update has reached one node and has yet to reach another. Updates spread slowly through fleets of constrained devices on low-bandwidth or intermittent links~\cite{desimone,edgeopus}, so mixed versions can last. Second, \emph{a table differs from its label} when an interrupted update or a corrupted flash page leaves a node announcing one policy and using another. Third, \emph{the treatment differs from the report} when the code that sends samples does something other than the rules say. A deployment needs to detect each fault, and it needs the first one to stay local, so that a changed camera rule stops the camera stream and leaves the command stream matched. One version label for the whole policy cannot do that, because any difference stops every stream, and without a comparison the changed stream passes unnoticed.

DDS Security authenticates participants~\cite{ddssec}, remote attestation can verify the firmware of a node when it joins~\cite{sera}, and runtime monitors check message flows against properties that a developer writes for each application~\cite{caldas,rosmontwo}. We instead derive the receiver's checks from the rules that drive the sender and bring those rules into endpoint matching.

We present policy-auditable DDS (\system{}), which gives the receiver one check for each fault (Figure~\ref{fig:workflow}). The endpoints share a finite policy table that maps a sample descriptor and a link tier to a 16-bit treatment codeword. We fingerprint the table separately for each of its eight criticality bands and place the fingerprints in DDS partition names, so the stock middleware matches a band only when both sides hold the same rules for it. Each sample carries its descriptor, its tier, and the codeword that the sender reports. The receiver's \emph{report check} compares that codeword with the entry in its own table. Its \emph{treatment check} compares the report with four effects at the receiver, namely the reliability of the writer, the spacing of sequence numbers, the number of copies, and undeclared gaps. We make three contributions.
\begin{itemize}
\item A policy representation for QoS decisions that an offline checker can enumerate in full, with band fingerprints that unmodified DDS matching enforces. A policy difference confined to one band refuses that band alone.
\item Two receiver checks against the same table. The report check exposes a sender whose table differs from its fingerprints, on any delivered sample that uses a differing entry, and the treatment check exposes a sender whose observable actions differ from its reports.
\item An evaluation on two embedded computers and a Cortex-M4 microcontroller. We wrote down the outcomes that would refute each claim before a \HnineTrials{}-trial campaign and observed none of them. A second campaign measures what the report and the checks cost.
\end{itemize}

In the first campaign, the publisher and the consumer held two valid policy versions that differ only in band C5. With band fingerprints, the consumer refused C5 and received every sample sent on bands C0, C1, and C3, whereas a whole-policy identifier refused all four streams and RxO matching alone delivered C5 under the old rule. In other arms, the report check flagged every decision that a sender made with an outdated or corrupted table behind current fingerprints, the treatment check flagged every violation from four injected execution faults, and neither check raised a false alarm. These results repeat six fault configurations over \HninePerArm{} trials each on an unimpaired link, and Section~\ref{sec:eval} gives the counts.

Section~\ref{sec:limits} discusses the limits of this work. The fault model covers an honest sender, the checks do not cover queue order or aggregation, and the experiments used synthetic streams on a two-host bench, not a deployed application.

\section{System and fault model}
\label{sec:model}
We consider one administrative domain, in which an operator writes a policy, checks it, and installs it on every participant together with its fingerprints. Each topic belongs to one of eight criticality classes, C0 (highest) to C7.

Let $\Pi_w$ and $\Pi_r$ be the tables held by a writer and a reader. For each sample, the writer forms a descriptor $q$, takes its link tier $\ell$, and looks up a codeword. It executes a treatment $p_{\mathrm{exec}}$ and reports a codeword $p_{\mathrm{rep}}$. Three relations should hold.
\begin{align}
\text{policy agreement}&\quad \Pi_w|_b=\Pi_r|_b,\label{eq:agreement}\\
\text{report consistency}&\quad p_{\mathrm{rep}}=\Pi_r[q,\ell],\label{eq:consistent}\\
\text{treatment consistency}&\quad \omega(p_{\mathrm{exec}})=\omega(p_{\mathrm{rep}}).\label{eq:execution}
\end{align}
Here $b$ is the band of $q$, that is, its criticality class, and $\omega$ keeps the codeword fields that our checks test at the receiver. Each relation fails under one fault of an honest sender, meaning one that may hold a faulty table or run faulty sending code but does not forge its reports. A receiver can test only the visible consequences of relation~\eqref{eq:execution}, and two of its four tests, on copies and on gaps, also presume a path that delivers every copy the writer sends. On a path that loses copies, even a writer that executes its reports exactly can fail them.

\emph{Policy difference.} The writer holds and announces another policy version. Relation~\eqref{eq:agreement} fails for the changed bands.

\emph{Table fault.} The table that the writer uses differs from the one its fingerprints describe, for example after a partial update or storage corruption. Relation~\eqref{eq:agreement} appears to hold, but relation~\eqref{eq:consistent} fails for the affected entries.

\emph{Execution fault.} The writer looks up and reports the right codeword, but its sending code does something else. Relations~\eqref{eq:agreement} and~\eqref{eq:consistent} hold, but relation~\eqref{eq:execution} fails.

The three faults can coexist, although a refused band carries no samples, so the two later checks run on agreed bands alone.

We assume that the reader's own table is the one the operator installed and that both sides use the same encoding. We also assume that the code that forms the report is sound, so that the descriptor, tier, and sequence number are those of the sample and the withheld count is what the classification step decided to withhold. An execution fault acts after that step, so a sample that the sending code drops leaves the declared count too small. A compromised writer that forges those values can pass every check. Authentication and access control belong to DDS Security~\cite{ddssec}, and the fingerprints here identify content without saying anything about its author.

Four requirements guide the design.
\begin{itemize}
\item \emph{Scope.} A difference in one band stops only that band.
\item \emph{Stock middleware.} Agreement runs on unmodified DDS.
\item \emph{Bounded cost.} Classification and the report check run on a sensor-class microcontroller without memory allocation.
\item \emph{Distinct events.} Each check raises its own event, so the operator can tell which relation failed.
\end{itemize}

Bands follow criticality alone, and agreement on a band means only that both sides hold the same rules for it. It reserves no capacity and bounds no delay. The reference policy also protects entries that close a control loop, whatever their band, and such an entry in a refused band is refused with the rest of that band. A deployment that needs those topics to survive a policy difference places them in a band of their own.

\section{Design}
\label{sec:design}

\begin{figure*}[t]
\centering
\includegraphics[width=\textwidth]{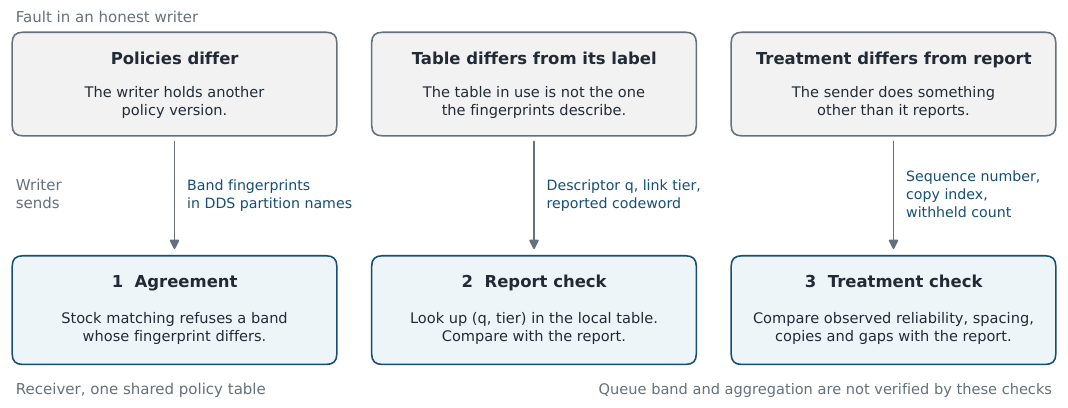}
\caption{The three checks of \system{}. Each column pairs a fault of an honest writer (top) with the information the writer sends and the receiver check that exposes the fault (bottom). All checks use one shared policy table. The present checks do not verify two codeword fields, the queue band and aggregation.}
\label{fig:workflow}
\end{figure*}

Figure~\ref{fig:workflow} pairs each fault with the check that exposes it. Agreement compares fingerprints of the shared policy table when endpoints discover each other, and the two later checks run on the samples of agreed bands.

\subsection{Policy table}
A 16-bit descriptor classifies each sample (Table~\ref{tab:encoding}). Its criticality $C$ belongs to the topic, and its validity $T$ encodes a source-age limit of $2^T$\,ms. Its novelty $N$ bins the change since the previous transmitted sample, and its coupling $K$ states how closely the topic is tied to a control loop. The role field accompanies the descriptor but takes no part in the lookup, so twelve of the 16 bits form the index. The writer also quantizes its estimate $\hat p$ of the delivery ratio to a link tier $\ell=\operatorname{round}(7\hat p)$.

\begin{table}[t]
\caption{Policy inputs and the output codeword.}
\label{tab:encoding}
\centering\footnotesize
\begin{tabular}{@{}lcl@{}}
\toprule
Field & Bits & Meaning \\
\midrule
\multicolumn{3}{@{}l}{\emph{Descriptor (16 bits)}}\\
Criticality $C$ & 3 & C0 highest, C7 unassigned\\
Validity $T$ & 4 & source-age limit $2^T$\,ms\\
Novelty $N$ & 3 & change ordinal, 0--7\\
Role $R$ & 2 & keyframe, delta, refresh, terminal\\
Reserved & 2 & excluded from the index\\
Coupling $K$ & 2 & relationship to a control loop\\
\midrule
\multicolumn{3}{@{}l}{\emph{Treatment codeword (16 bits)}}\\
Admission & 1 & admit or shed\\
Reliability & 1 & best-effort or reliable\\
Redundancy $r$ & 3 & extra copies, 0--7\\
Queue band & 3 & 0 highest, 7 lowest\\
Aggregation & 1 & forbidden or allowed\\
Downsampling $d$ & 4 & keep one in $2^d$ samples\\
Reserved & 3 & unassigned\\
\bottomrule
\end{tabular}
\end{table}

The table index places criticality first.
\begin{align}
s(q)&=(C\ll9)\,|\,(T\ll5)\,|\,(N\ll2)\,|\,K,\\
i(q,\ell)&=8s(q)+\ell.\label{eq:index}
\end{align}
The 4\,096 descriptor rows and eight tiers give 32\,768 entries of one 16-bit codeword each, and each band is a contiguous block of 4\,096 entries. For example, a command with $(C,T,N,K)=(1,11,7,2)$ at tier~5 selects entry 7\,157. In our reference policy that entry holds \texttt{0xc800}, which means admit, reliable, and one extra copy, with the other fields zero.

Our reference policy is \texttt{physical-ai-default} version~1.0.0, a fixed set of rules that makes no claim to be optimal. It admits every entry with $C\leq1$ or $K\geq2$ without aggregation or downsampling, and it weakens or sheds other traffic as the tier falls. The table holds 48 distinct codewords and 608 shed entries, all in bands C4 to C7. No topic uses band C7, but its entries are checked and fingerprinted like the others. This policy ignores validity, so its 16 validity slices are identical. Version~1.1.0, which we use to study updates, changes one rule. On tiers 5 to 7, bulk traffic in band C5 keeps one sample in two where version 1.0.0 keeps one in four, a change that touches \HnineChanged{} entries, all in band C5.

Because the table is finite, an offline checker reads every entry before deployment and enforces three rules. Between adjacent bands, the treatment of the more critical band must be at least as strong in every field (admission, reliability, redundancy, queue band, aggregation, and downsampling). Every entry with $C\leq1$ or $K\geq2$ must admit its sample with no aggregation and no downsampling, and every band must admit at least one entry. The first rule compares fields one by one, so a gain in one field cannot offset a loss in another, and a shed entry in the less critical band satisfies it whatever its other fields hold. Both policy versions pass the checker. It establishes the internal order of a policy, and whether the policy suits a network is left to the operator.

\subsection{Agreement by band}
Let $\operatorname{enc}(\Pi|_b)$ serialize band $b$ in index order as little-endian 16-bit words. Using the 256-bit Secure Hash Algorithm (SHA-256)~\cite{fips180}, we compute for each band
\begin{align}
d_b&=H(\texttt{paqos-band-v1}\,\|\operatorname{u8}(b)\|\operatorname{enc}(\Pi|_b)),\\
f_b&=\operatorname{trunc}_{64}(d_b).\label{eq:band}
\end{align}
Because $f_b$ depends on the entries of band $b$ alone, a change inside one band leaves the other seven fingerprints as they were, with no assumption about the hash function.

\emph{Partition names.} DDS matches a writer and a reader only if their publisher and subscriber share a partition name~\cite{omgdds}. We give each band its own publisher and subscriber and name their partition \texttt{pa1-b}$b$\texttt{-}$f_b$, with the band number in decimal and the fingerprint as 16 hexadecimal digits, for example \texttt{pa1-b5-65420db14415ea28}. Each publisher and subscriber carries exactly one such name and no wildcard, because DDS also matches partition names by pattern. The stock middleware then matches a band exactly when both sides announce the same entries for it, up to a fingerprint collision. DDS raises no event for a mismatch, so the reader takes the peer's partition name from discovery and raises a \emph{band refused} event when a writer of its topic carries another fingerprint.

\emph{Participant user data.} As an alternative, each participant announces eight four-byte fingerprints in its user data, and the application creates readers for agreed bands alone. This carrier needs no partition and uses shorter fingerprints, but it places the gate in application code.

\emph{Whole-policy identifier.} For comparison, we also define one identifier for the whole table,
\begin{equation}
\rho=H(\texttt{paqos-root-v2}\,\|\,m\,\|\,d_0\|\cdots\|d_7),\label{eq:root}
\end{equation}
where $m$ holds the format version, policy name, and policy version, each with its length. Comparing $\rho$ alone accepts or refuses all bands together. Since $m$ holds the version label, $\rho$ also differs for equal entries under different labels.

Agreement means equal rules, which is stricter than the one-directional compatibility of RxO. RxO matching applies to every endpoint pair, and agreement never overrides it.

\subsection{Report check}
Each sample carries its descriptor $q$, the tier $\ell$, and the reported codeword $p_{\mathrm{rep}}$. The reader computes $e=\Pi_r[i(q,\ell)]$ and compares it with $p_{\mathrm{rep}}$, and a difference raises a \emph{report failure} event that records the inputs, the expected codeword, and the reported one. In the command example above, a report of \texttt{0xc800} passes, whereas a writer whose copy of entry 7\,157 has lost the redundancy bit reports \texttt{0xc000} and fails. The check keeps no state between samples, so fragmentation, reordering, and loss of other samples leave its verdict unchanged. The lookup ignores the role and reserved bits and uses the low three bits of the tier, so every input selects an entry. The reader also checks that the descriptor names the band of the topic on which the sample arrived.

\subsection{Treatment check}
\label{sec:treatment}
A report can be correct while the sender does something else, so the treatment check compares the report with four effects that the receiver can observe. We call a sample that the application generates a \emph{source sample}, one that the sender keeps a \emph{carried sample}, and each transmission of it a \emph{copy}.

\emph{Reliability.} Endpoint discovery tells the reader whether the writer of each sample is reliable or best-effort. The check compares that kind with the reliability bit of the report, and it does not observe retransmissions.

\emph{Downsampling.} A sender that keeps one sample in $2^d$ sends the source samples whose sequence number is a multiple of $2^d$. Any other carried sequence number is a violation.

\emph{Redundancy.} With $r$ extra copies reported, $1+r$ must arrive.

\emph{Omission.} Each carried sample declares how many source samples the writer withheld since the previous carried one, by shedding or by downsampling, and an end record closes the stream. A gap in the sequence numbers that differs from the declared count is an undeclared omission, and a carried sample that reports a shed codeword is also a violation.

The first two parts run on each sample, and their verdicts hold whatever the path loses. The last two count what arrives and presume that every copy arrives, so a lost copy or a lost sample raises the same flag as a sender fault. They also keep state, since our endpoint keeps one record for each carried sample and runs them when the stream ends, which suits a session of known length. One open record per stream is enough where the application receives the copies and the end record of a stream in the order sent, across its reliable and its best-effort writer. The receiver can then decide a sample when the next carried sample of its stream arrives, and a stream that falls silent, or whose end record is lost, leaves its last sample undecided. Section~\ref{sec:faults} replays our logs through this streaming form. The present checks do not verify two codeword fields, namely the queue band, which orders samples inside the sender, and aggregation.

\subsection{Implementation}
A Rust library\footnote{The source code is at \url{https://github.com/shakoorlab-org/dds-pa}. The tag \texttt{artifact-2026-12-11b} marks the files of this paper.} implements the codecs, the policy generator, raw and dictionary-coded lookup, the fingerprints, the offline checker, and the report check. Its classification core builds without the standard library and allocates no memory. A command-line tool exports each table with its fingerprints, and the C++ DDS endpoints load those files. Writer and reader therefore use the bytes that the checker read.

The endpoints run on unmodified Fast~DDS~\cite{fastdds}. The report is part of the data type and adds 15 bytes of fields to each sample. The fields are a four-byte sequence number, a four-byte withheld count, the descriptor, the codeword, the tier, a copy index, and a flag byte that marks the end record. These are field sizes, and Section~\ref{sec:session} measures the bytes on the wire. Each stream uses a reliable topic and a best-effort topic. The writer picks one per sample from the reliability bit of the codeword and sends any extra copies through the same writer, on the same path. Although the middleware is unmodified, the application is not, because each data type gains the report fields, each stream a second topic, and each band its own publisher and subscriber. The wire protocol~\cite{rtps} is unchanged.

\section{Analysis}
\label{sec:analysis}
We state what each check establishes, how likely a fingerprint is to hide a difference, and what the mechanism costs.

\subsection{What each check establishes}
Table~\ref{tab:scope} gives the scope of the three checks. Agreement compares identifiers of the policy, so it cannot see whether a writer classifies with the table those identifiers describe. The report check closes that gap for every delivered sample, because it compares the writer's output with the reader's own entry. It sees an entry only through such a sample, so a faulty entry that no sample selects, or one that sheds its sample, stays hidden. The treatment check then tests four effects of the execution against the report.

\begin{table}[t]
\caption{Scope of the three checks.}
\label{tab:scope}
\centering\footnotesize
\begin{tabular}{@{}p{.17\columnwidth}p{.37\columnwidth}p{.36\columnwidth}@{}}
\toprule
Check & Establishes & Leaves open\\
\midrule
Agreement & Both sides announce the same entries for a band, up to a fingerprint collision. & Whether the writer uses the table it announces. Whether both sides form descriptors and tiers alike.\\
Report check & The reported codeword is the reader's entry for the carried descriptor and tier. & Whether the carried inputs are true. What the sender did. Entries that no delivered sample uses.\\
Treatment check & The writer's declared reliability, the carried sequence numbers, the copy count, and the gaps are those the report allows. & Queue band and aggregation. Path loss against sender fault. Truth of declared counts. Samples withheld beyond the policy and declared.\\
\bottomrule
\end{tabular}
\end{table}

The report check establishes relation~\eqref{eq:consistent} for each delivered sample, whatever table the writer holds, and the treatment check tests four consequences of relation~\eqref{eq:execution} on the samples that arrive. A stream that passes both therefore shows no departure, in the four effects tested, from the treatment that the reader's policy assigns to the carried inputs. When every copy and every end record arrives, passing is necessary for relation~\eqref{eq:execution}, but it does not prove the relation. Consider a sender that keeps one sample in eight where its policy says one in four, and that declares the extra samples as withheld. Every carried sequence number is a permitted one and every gap equals its declared count, so the sender passes. A flag, in turn, shows a sender fault only as far as the path is known. The redundancy and omission parts assume complete delivery, which held on our bench, and on a lossy path their flags mean a sender fault or a loss.

A report alone tells the reader what treatment the sender declares, and only the reader's own table says whether it is the right one, which is why both ends must hold the same rules. The report check could work without agreement, but the reader would then receive the samples of a changed band and flag them one by one after delivery, where agreement refuses the band before any sample flows. Agreement also needs the report check, since a table fault leaves the fingerprints equal.

\subsection{Fingerprint collisions}
Agreement can accept two different bands if their fingerprints collide. If we model truncated SHA-256 outputs as uniform random values, two distinct versions of a band collide with probability $2^{-64}$ for the eight-byte fingerprint in a partition name. Among $n$ distinct versions of one band, the chance of any collision is about $n(n-1)/2^{65}$, or $2.7\times10^{-12}$ for 10\,000 versions. The four-byte fingerprint of the user-data carrier gives $1.2\times10^{-2}$, so we recommend the eight-byte form. Both lengths guard against accidental differences in a managed domain, whereas an adversary who can choose table contents calls for full digests and authenticated distribution~\cite{tuf}.

\subsection{Cost}
\emph{Storage.} The raw table occupies $32\,768\times2=65\,536$ bytes. A table of $M$ entries that uses $k$ distinct codewords fits in a dictionary of $k$ codewords and $M$ indexes of $w(k)=\max(1,\lceil\log_2 k\rceil)$ bits.
\begin{equation}
B(M,k)=2k+\left\lceil\frac{M\,w(k)}{8}\right\rceil\ \text{bytes}.\label{eq:memory}
\end{equation}
Version 1.0.0 has $k=48$ and needs 24\,672 bytes. A device that handles only bands C0 and C1 stores $M=8\,192$ entries with $k=7$ in 3\,086 bytes. Because this policy ignores validity, a coding that drops that dimension would need 1\,632 and 206 bytes, which we computed but did not build. Fingerprints cover the expanded entries, so devices with different storage formats agree on the same policy.

\emph{Processing.} A raw lookup is a few shifts, one addition, and one load. A coded lookup adds a bit extraction and a dictionary access, and the report check adds one comparison. None of these steps searches a rule list, allocates memory, or depends on the number of peers. The per-sample parts of the treatment check are two comparisons, while its per-stream parts need the records that Section~\ref{sec:treatment} describes.

\emph{Network.} Each endpoint announces one 23-character partition name, and the report adds 15 bytes of fields per sample.

\section{Evaluation}
\label{sec:eval}
Our first question was whether agreement by band confines a policy difference to the band that changed while the other bands keep their delivery and timing. The second and third were whether the report check catches a table fault that agreement accepts, and whether the treatment check catches an execution fault that the report check accepts. We also measured the report check over a fragmenting, reordering transport and on a microcontroller, and the cost of the report and the checks in a DDS session, and we summarize five further campaigns.

\subsection{Setup}
\begin{figure*}[t]
\centering\includegraphics[width=\textwidth]{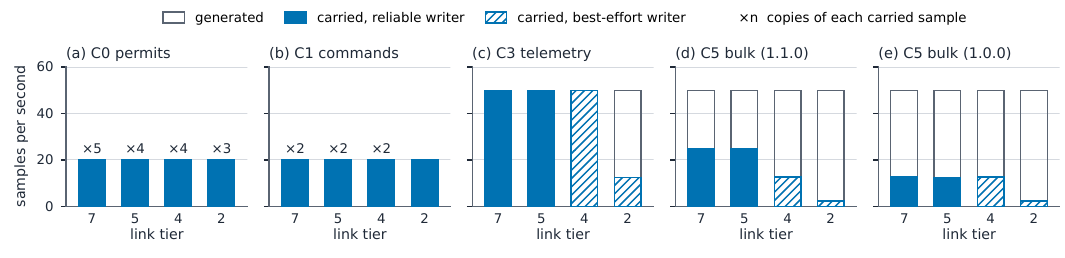}
\caption{Treatment of each stream at each link tier, from the publisher's log. Panels (a) to (d) show policy version 1.1.0, and panel (e) shows band C5 under version 1.0.0. Every count was the same in all \HninePerArm{} trials of its arm, and every carried sample arrived.}
\label{fig:treatment}
\end{figure*}

A TS-7970 embedded computer published to an NVIDIA Jetson Nano over an isolated, unimpaired Gigabit Ethernet link, and both ran unmodified Fast~DDS 2.11.2~\cite{fastdds}. The publisher sent four streams. Permits on C0 and commands on C1 ran at 20\,Hz with no payload, telemetry on C3 at 50\,Hz with 256-byte payloads, and bulk data on C5 at 50\,Hz with 8\,192-byte payloads. Each stream had a fixed descriptor, except that every fifth C5 sample carried a higher novelty. The publisher classified every sample with a scripted link tier of 7, 5, 4, and 2 for three seconds each, and it executed the checked part of each codeword, that is, admission, downsampling, extra copies, and the choice of a reliable or best-effort writer. Figure~\ref{fig:treatment} shows the treatment that resulted for each stream at each tier. One trial comprised a fresh consumer, a fresh publisher, and \HnineSourcePerTrial{} source samples. We count distinct samples and never copies.

The consumer held policy version 1.1.0 in every trial, while eleven arms varied what the publisher announced, which table it used, and whether its sending code misbehaved. We ran \HninePerArm{} trials for each arm, \HnineTrials{} in total, in 30 blocks that each held the eleven arms in random order.

Before the first counted trial, we fixed the trial plan, the analysis, and the outcomes that would refute each claim. Agreement by band is refuted if the consumer refuses a band other than C5, receives a C5 sample, or raises no refusal event. It is also refuted if, against the arm with one policy on both sides, the delivery ratio of C0 or C1 falls by more than 0.01 or their 99th-percentile (p99) gap between receipts grows by more than 25\,ms, half their period, with the 95\,\% interval of the difference beyond that bound. Either check is refuted by one missed violation or one false alarm in any arm. The supplement lists two further outcomes, which refute the premises of the fault experiments, and six conditions on the apparatus that a trial had to meet. These conditions are independent of the outcome, and \HnineDiscardedText{}

An analysis script rebuilt the violations in each trial from the publisher's log of its action on every source sample and from the consumer's raw receipt records. It then compared them with the flags that the consumer raised, so the ground truth does not depend on the consumer's checks. A violation is one record at which a relation fails, that is, the received sample itself or, for an undeclared omission, the next record after the gap. We report trial medians with 95\,\% percentile-bootstrap intervals from 10\,000 resamples. The two hosts shared no clock, so we report no one-way latency.

\subsection{Agreement when policy versions differ}
\label{sec:update}
In four arms the publisher still held version 1.0.0, as if an update had reached the consumer alone. Each side kept its version for the whole trial, so the experiment covers a standing mismatch rather than the switch from one table to the next. The arms differ in what carries agreement, namely band fingerprints in partition names, band fingerprints in participant user data, the whole-policy identifier in user data, or nothing at all. In the last arm, RxO matching had nothing to refuse, because both policy versions imply the same endpoint settings. A fifth arm, with version 1.1.0 on both sides, serves as the reference, and Table~\ref{tab:rollout} gives the outcome.

\begin{table}[t]
\caption{Version mismatch by carrier of agreement (\HninePerArm{} trials per row).}
\label{tab:rollout}
\centering\footnotesize\setlength{\tabcolsep}{2.6pt}
\begin{tabular}{@{}lccccl@{}}
\toprule
Agreement carried by&Refused&\shortstack{Delivered\\(\%)}&C5&\shortstack{Gap\\(ms)}&Event\\
\midrule
\HnineRolloutRows
\bottomrule
\end{tabular}

\vspace{3pt}
\begin{minipage}{\columnwidth}\footnotesize
The publisher holds version 1.0.0 and the consumer 1.1.0, except in the first row. Delivered is the share of the distinct samples sent on C0, C1, and C3. C5 is the median number of C5 samples received per trial. Gap is the median p99 gap between C0 receipts.
\end{minipage}
\end{table}

With band fingerprints, the consumer refused band C5 in all \HnineRollTrials{} trials, raised the refusal event, and received no C5 sample. It received all \HnineRollSafetyDelivered{} samples that the publisher sent on C0, C1, and C3, \HnineCarrierDelivered{} with each carrier. The whole-policy identifier refused every band, so a change to the downsampling of bulk data stopped the command stream. With RxO alone, all four streams matched and no event reported that the policies differed. The consumer received a median of \HnineNoneCfivePerTrial{} C5 samples per trial where its own policy called for \HnineIdentCfivePerTrial{} (Figure~\ref{fig:treatment}, panels (d) and (e)). The report check, which also ran in this arm, flagged a median of \HnineNoneReportMedian{} of them per trial, each after delivery.

\begin{figure}[t]
\centering\includegraphics[width=\columnwidth]{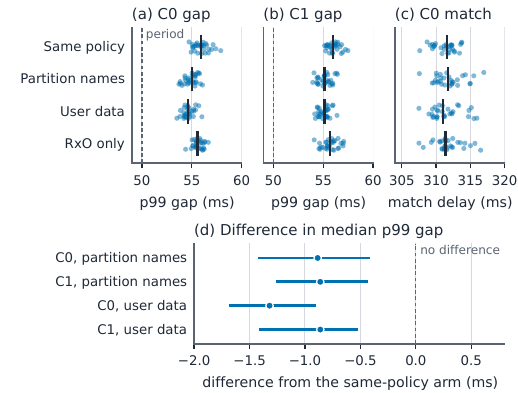}
\caption{Timing of the agreed streams when the policy versions differ. A point is one trial and a tick is the median of \HninePerArm{} trials. (a), (b) The p99 gap between receipts on C0 and C1, against the 50-ms period. (c) Delay from participant discovery to the first C0 match. (d) Difference in the median p99 gap from the arm with one policy on both sides, with its 95\,\% interval.}
\label{fig:timing}
\end{figure}

On this bench, the agreed bands lost no sample and their gaps did not grow (Figure~\ref{fig:timing}). The median p99 gap between C0 receipts was \HnineGapCzeroPart{}\,ms with partition names and \HnineGapCzeroIdent{}\,ms with one policy on both sides, a difference of \HnineGapDiffCzeroPart{}\,ms (95\,\% interval \HnineGapDiffCzeroPartLow{} to \HnineGapDiffCzeroPartHigh{}). The C1 difference was \HnineGapDiffConePart{}\,ms (\HnineGapDiffConePartLow{} to \HnineGapDiffConePartHigh{}), and panel (d) gives the same differences for user data. Every interval lies below zero, far inside the 25-ms bound. The absent C5 traffic is a possible cause of the shorter gaps, but the experiment did not isolate it. The median delay from participant discovery to the first C0 match was \HnineMatchPart{}, \HnineMatchUser{}, and \HnineMatchNone{}\,ms with partition names, user data, and RxO alone.

A refused band sends nothing to the consumer, so this experiment measures the scope of agreement and says nothing about how bands share a congested link.

\subsection{Table faults and execution faults}
\label{sec:faults}
The other arms injected the two faults that agreement cannot see. Each publisher announced the fingerprints of version 1.1.0, and agreement accepted all four bands in every trial.

\emph{Table faults.} In one arm the publisher classified with version 1.0.0, as after an interrupted update. In another it used version 1.1.0 with two flipped bits, one of which removed the extra copy from the C1 command entry at tier~5 while the other made the C3 telemetry entry at tier~4 reliable. In both arms the publisher executed and reported whatever its faulty table said. The streams used \HnineEntriesUsed{} table entries, including four of the \HnineChanged{} changed ones and both corrupted ones.

\emph{Execution faults.} In four arms the publisher held the right table and reported correctly, but its sending code misbehaved in one way per arm. It sent one copy whatever the redundancy field said, sent samples reported as reliable through the best-effort writer, ignored the downsampling exponent, or dropped every tenth carried sample without declaring it.

\begin{table}[t]
\caption{Violations present and detected (\HninePerArm{} trials per row).}
\label{tab:checks}
\centering\footnotesize\setlength{\tabcolsep}{3pt}
\begin{tabular}{@{}lrrrr@{}}
\toprule
&&\multicolumn{2}{c}{Detected by}&\\
\cmidrule(lr){3-4}
Injected fault&Present&\shortstack{report\\check}&\shortstack{treatment\\check}&\shortstack{False\\alarms}\\
\midrule
\HnineCheckRows
\bottomrule
\end{tabular}

\vspace{3pt}
\begin{minipage}{\columnwidth}\footnotesize
A violation is a received sample, or an end record for \HnineEndRecordIds{} omissions of the last row. Fingerprints matched in all rows, so agreement accepted every band.
\end{minipage}
\end{table}

Table~\ref{tab:checks} shows that each check caught its own fault and stayed silent on the other. The report check flagged all \HnineSkewDetected{} samples that used a changed or corrupted entry, and the treatment check raised no flag in those \HnineSkewTrials{} trials, because the publisher did what it reported. In the \HnineExecTrials{} execution-fault trials, the report check raised none, because every report equaled the table entry, while the treatment check flagged all \HnineExecDetected{} violations. These counts repeat six fault configurations, so they show repeatability rather than coverage of possible faults. An enumeration off the bench, described in the supplement, extends the two table faults to all 524\,288 single-bit corruptions of the table. The report check flags 270 of the 320 that touch an entry that the workload looks up, and under the other 50 no sample of that entry is delivered.

The endpoint raised redundancy and omission flags only when a stream ended, and a long stream needs them sooner. After the campaign, we replayed the receipts of all \HnineTrials{} trials through the streaming form of Section~\ref{sec:treatment}, which holds one open record per stream where the endpoint had held up to \HnineReplayHeldMax{}. The replay raised the same \HnineReplayFlags{} redundancy and omission flags as the endpoint in every trial, and no other. It decided a redundancy flag a median of \HnineReplayRedMedian{}\,ms (at most \HnineReplayRedMax{}\,ms) after the first copy of the sample arrived, and an omission flag a median of \HnineReplayOmitMedian{}\,ms (at most \HnineReplayOmitMax{}\,ms) after the last sample before the gap. In all \HnineReplayStreams{} streams, \HnineReplayBothWriters{} of which used both writers, no copy arrived out of order and no receipt followed its end record. The delays are observations and no bound, because a flag waits for the next carried sample or the end record of its stream and stays pending without one. The replay is an analysis of the logs rather than the code that ran.

Across the eleven arms, the consumer received \HnineChecked{} samples, and \HnineWithViolation{} of them carried a violation. The checks missed \HnineMissedText{} and raised \HnineFalseText{} on the other \HnineConsistent{}. That count includes a correction of \HnineEndRecordIds{} samples that we made to the analysis after the campaign, which the supplement describes, and no other result changed. \HnineVerdictText{} The link was unimpaired, and every sample that the publisher sent to a matched reader arrived.

\subsection{Report check over the transport}
\label{sec:transport}
The report check keeps no state, so the transport should leave its verdicts unchanged, and a separate campaign of \HoneTrials{} trials confirmed it. A Jetson writer sent 500 reliable samples per trial to a TS-7970 reader, 50 of them with a wrong codeword, in three conditions of 30 trials each, which were one datagram per sample, \HoneFragments{} fragments per sample, and a relay that delayed three in four datagrams by 50\,ms. The check flagged all \HoneInjected{} wrong reports and none of the \HoneHonest{} correct ones.

\subsection{Cost on a microcontroller}
\label{sec:mcu}
We ran the classification core with policy version 1.0.0 on an nRF52840, a 64-MHz Cortex-M4, in isolation (Table~\ref{tab:mcu}). The debug cycle counter timed 10\,000 lookups per trial, with 30 trials per configuration. Counts include call and return, and an empty function took \HfiveBaselineCycles{} cycles.

\begin{table}[t]
\caption{Lookup and report check on a 64-MHz Cortex-M4.}
\label{tab:mcu}
\centering\footnotesize\setlength{\tabcolsep}{3pt}
\begin{tabular}{@{}lrrrrrr@{}}
\toprule
&\multicolumn{3}{c}{Cycles}&Median&Flash&RAM\\
\cmidrule(lr){2-4}
Configuration&med.&p99&off&($\mu$s)&(B)&(B)\\
\midrule
\HfiveTableRows
\bottomrule
\end{tabular}

\vspace{3pt}
\begin{minipage}{\columnwidth}\footnotesize
Cycles are given with the cache on (median, p99) and off (p99). Flash is the measured function and its table. RAM is the static data that the configuration adds, without the stack. The last row is the report check on the coded table.
\end{minipage}
\end{table}

A raw lookup from flash took a median of \HfiveRawCycles{} cycles. Dictionary coding raised the median to \HfiveCodedCycles{} cycles, or \HfiveCodedMicros{}\,$\mu$s, and cut the full table and its lookup code to \HfiveFlashAll{} bytes of flash, of which the table takes the 24\,672 bytes of Equation~\eqref{eq:memory}. A device that stores bands C0 and C1 alone needed \HfiveFlashSafety{} bytes. The coded report check took \HfiveAuditCycles{} cycles, or \HfiveAuditMicros{}\,$\mu$s, in 24\,851 bytes. With the cache off, the largest p99 was \HfiveWorstCycles{} cycles (\HfiveWorstMicros{}\,$\mu$s). These values are observations and give no bound on the worst-case execution time. In every trial the device reproduced the host's hash of all 32\,768 table outputs, and its check gave the right verdict on every entry, with the correct codeword and with one bit flipped.

\subsection{Cost in a DDS session}
\label{sec:session}
A separate campaign measured what the report and the checks cost on this bench by running the workload of the reference arm with two builds of the endpoints. One build carried the report and ran both checks. In the other, the publisher treated every sample in the same way and sent no report and no end record, and the consumer held no table and ran no check. Both builds carried the fingerprints in partition names. We fixed the protocol beforehand and ran \HtenPerArm{} blocks, each with one trial per build in random order (Table~\ref{tab:cost}).

\begin{table}[t]
\caption{Cost of the report and the checks in one 12-s trial (\HtenPerArm{} trials per build).}
\label{tab:cost}
\centering\footnotesize\setlength{\tabcolsep}{3pt}
\begin{tabular}{@{}lrrr@{}}
\toprule
Per trial&Without&With&Difference\\
\midrule
\HtenTableRows
\bottomrule
\end{tabular}

\vspace{3pt}
\begin{minipage}{\columnwidth}\footnotesize
Without and With are medians. Difference is the median within-block difference with its 95\,\% interval. Processor time and peak memory are per process.
\end{minipage}
\end{table}

The report and the end records added \HtenTxDiff{} bytes per trial toward the consumer, which is \HtenTxDiffPct{}\,\% of the traffic without them and \HtenTxPerCopy{} bytes for each of the \HtenCopies{} copies. The data type accounts for 12 of those bytes, because alignment absorbs 3 of the 15. This cost is fixed per copy, so its share depends on the sample size. Before protocol headers, the serialized sample grows from 36 to 48 bytes on the two streams without payload and from 8\,228 to 8\,240 bytes on C5. The consumer used \HtenConCpuDiff{}\,ms more processor time per trial (\HtenConCpuPct{}\,\%). That time covers all that our endpoint does for the two checks, which includes a lookup of the writer's kind for each copy and a record of each carried sample, and the campaign does not divide it. It averages about 120\,$\mu$s per copy, far more than one lookup, and we did not profile where it goes. The other median differences are below 1\,\%, and no check raised a flag.

\subsection{Further campaigns}
\label{sec:further}
Five further campaigns tested ideas around the three checks. The supplement reports them, and four of their outcomes bound the mechanism. Stock Fast~DDS already reported every lost sample to the reader as a count, and a shed declaration added the sample identities and the declared decision in \HtwoTrials{} of \HtwoAttempts{} attempts. A policy digest in participant announcements saved no discovery traffic. Shedding bulk frames did not improve the delivery of relay commands under loss that a filter imposed whatever the load. A receiver's estimate of the link tier flagged \HsevenDetAll{} of \HsevenOverAll{} scripted overstatements, but it also flagged honest moving senders on a median of \HsevenVaryFA{}\,\% of steps, too often to gate agreement.

\section{Discussion}
\label{sec:limits}
We describe how an operator would use the three events, what the checks add to simpler practices, and their limits.
\subsection{Using the checks}
A band refusal means that two nodes hold different rules for one band. It is the normal state of an update in progress and should clear when both nodes hold the new table, a step that we did not test. When a report failure occurs on an agreed band, a sender has reported a codeword that the receiver's table does not hold. The likely cause is a table that differs from the one the sender announces, and the first repair is to reinstall the policy on that node. The receiver's own table can be the faulty one instead, and the event alone does not say which. After a treatment violation, the operator should look at the sending code or, on a lossy link, at the path, because the observed delivery differed from the report.

We recommend partition names as the carrier, because stock matching enforces them and they need no gate in application code. The partition and the reliability of each discovered writer belong to the built-in publication data that the DDS specification defines~\cite{omgdds}, so the mapping should carry over to other implementations, although we tested only Fast~DDS.

Because a difference in band C1 stops its commands until both sides hold the same table, an operator should change a critical band in a planned window. DDS lets an application change a partition while its endpoints run, so a node could move to a new table without a restart. A reader could also hold both tables during an update and join the partitions of both, checking each writer against the table that it announces. We did not test that switch, this overlap, or rollback protection.

\subsection{What the checks add}
We compare the checks with three simpler practices.

\emph{Band labels written by hand.} An operator can write a version label for each band into a partition name. Stock matching treats that name as it treats ours, so our partition arm covers both. A fingerprint differs from such a label in two ways. First, it is computed from the entries, so nobody has to decide which bands an update changed, and the name describes the bytes that the offline checker read. Second, a name of either kind is silent when the table in use differs from it. In our two table-fault arms, agreement accepted every band, and the report check flagged all \HnineSkewDetected{} samples that used a differing entry.

\emph{A hash of the table at startup.} A node can recompute its fingerprints from its table when it starts, and we recommend that step. Such a node announces an outdated table truthfully, so agreement refuses the affected bands. The step covers only one moment on the sender, since a table that changes afterward keeps the fingerprints it had. Repeating it on a schedule narrows that window and reaches the entries that no sample uses, which the report check cannot, but the receiver cannot tell whether the sender ran either. Our endpoints took their fingerprints from a separate file, so the table-fault arms model both cases. The report check, by contrast, gives the receiver its own evidence on each delivered sample.

\emph{Monitors of delivered data.} An application can watch the rate or the deadline of each topic, and DDS reports lost samples and missed deadlines to a reader~\cite{omgdds}. Such a monitor needs a bound for each topic, and under adaptation the right bound moves with the link. In Figure~\ref{fig:treatment} the policy carries the C5 stream at 25 samples per second on a good link and at about 2 on a poor one. A fixed bound therefore flags the policy's own downsampling or misses a sender that starts it too early. We ran no such monitor, but two of our execution faults show what it could not see. With the extra copies missing, and with reliable samples on the best-effort writer, the consumer received all \HnineLatentPerArm{} carried samples of the arm, as many as without a fault. The treatment check flagged all \HnineLatentViolations{} violations in those two arms. Such a fault removes protection that the link has yet to need, and delivered data would show it only after a loss. The report states the treatment that each sample should have had, so one check follows the link on every topic.

\subsection{Limits}
The checks cover only part of what a sender does. The report check sees a table entry only when a delivered sample uses it, and no check verifies the queue band or aggregation. The fingerprints cover the table and, through the band number in each partition name, the band of each topic, but not the code that forms the novelty field or the tier. Two nodes that differ there pass every check, and a writer takes one tier whatever links its readers use. The omission and redundancy parts cannot tell a sample that the path lost from one that the sender dropped. Fast~DDS gives the reader the writer's sequence number of each sample, which a sample dropped before the write never consumes, so a gap without a missing number would point to the sender, a test that we have not built. The fault model covers an honest writer, and a writer that forges descriptors, tiers, or counts can pass every check, as can one that withholds more than its policy allows and declares the larger count. Our evidence comes from one bench with one publisher, one consumer, an unimpaired wired link, synthetic streams, scripted link tiers, one release of one DDS implementation, and six injected fault configurations. We measured the cost of the report and the checks in a DDS session for one workload. Of the partitions we measured only the delay to the first match, and of the second topic of each stream nothing. The microcontroller ran in isolation, outside any DDS session. Finally, we have not shown that what the checks tell a receiver improves an application task.

\section{Related work}
\label{sec:related}
\emph{DDS and its QoS model.} DDS defines endpoint QoS policies, RxO compatibility, status events, and a wire protocol~\cite{omgdds,rtps}, and ROS~2 builds on it~\cite{macenski,gambo}. The XTypes extension also matches endpoints on their data types, which they identify by hashes~\cite{xtypes}. Alaerjan formalizes the DDS QoS policies and their dependencies~\cite{alaerjan}, and Lee et~al. derive 40 dependency rules among them and validate the settings of a ROS~2 package offline~\cite{leeqos}. All of it concerns settings and data types that DDS defines. \system{} adds the application rules that decide what a sender does with each sample, and brings them into stock matching through the partition.

\emph{Publish/subscribe for IoT.} Surveys compare the middleware and protocols that IoT systems use to move data~\cite{alfuqaha,razzaque,ngu}. MQTT offers three delivery levels through a broker~\cite{mqtt}, and Zenoh targets data distribution from microcontrollers to the cloud~\cite{zenoh}. A comparative study evaluates DDS, MQTT, and Zenoh over wired, wireless, and cellular networks~\cite{zhangmw}, and Saif and Matrawy tune publish/subscribe over QUIC~\cite{saifquic}. On microcontrollers, micro-ROS reaches DDS through a client and an agent~\cite{microros}, and WQTT lets a microcontroller act as the broker~\cite{wqtt}. These studies select and tune delivery settings. Our question starts after that selection and asks whether two endpoints hold the same rules and the sender follows them.

\emph{Choosing a treatment.} QoS-aware middleware derives and adapts treatment, and Ingl\'es-Romero et~al., for example, generate adaptive DDS behavior from models~\cite{ingles}. Differentiated Services marks packets with compact codepoints that select a forwarding treatment~\cite{rfc2474}, and work on the age of information studies how often a source should send to keep a receiver current~\cite{kahraman}. Any of them could produce our table entries, because \system{} takes the table as given and checks that both ends hold it and that reports and observed effects match it.

\emph{Runtime verification.} Runtime verification compares an execution with a specification~\cite{rv}. ROSMonitoring~2.0 places monitors between ROS nodes and checks topics and services against formal properties~\cite{rosmontwo}, and Caldas et~al. give guidelines for ROS-based systems that support such monitors~\cite{caldas}. Li et~al. apply stream-based runtime verification to industrial control systems through an OPC~UA bridge~\cite{lirv}. Our checks are a narrow case of the same idea, in which the specification is a finite table, so the offline check is an enumeration and the report check is one lookup and one comparison, which fit a microcontroller. Because the same table drives the sender, the checks need no property written for each application.

\emph{Identifying and attesting state.} Hash trees identify large objects and localize differences between copies~\cite{merkle}, and band fingerprints are a one-level form of that idea, sized to fit a partition name. The Update Framework protects the distribution of updates against key compromise~\cite{tuf}, and recent systems deliver firmware to constrained devices as compact patches or from peer to peer~\cite{desimone,edgeopus}. DDS Security authenticates participants and controls their access~\cite{ddssec}. SERA adds remote attestation to the micro-ROS handshake, so a microcontroller proves its firmware before it joins~\cite{sera}. Our treatment check is far weaker than attestation, since it covers only four effects of an honest sender, but it needs no trusted hardware.

State-of-the-art solutions validate the settings and types that endpoints declare, select or adapt a treatment, monitor properties written for one application, and attest the software of a node. \system{} combines agreement on the adaptation rules by band, enforced by stock matching, with receiver checks of the reported decisions and of four observable effects of delivery. To our knowledge, none of them combines the two.

\section{Conclusion}
This paper presented \system{}, which lets a DDS receiver check the rules that decide what a sender does with each sample. QoS matching leaves those rules out, because it compares only the settings that endpoints declare. Fingerprints of a shared policy table, carried in partition names, let stock matching refuse the one band whose rules differ. A report check then exposes a sender whose table is not the one it announced, whenever a delivered sample uses an entry that differs, and a treatment check tests the sender's observable actions against its reports. On our bench, with an unimpaired link, each check flagged every instance of the six faults that we injected and raised no false alarm. The report check alone cost \HfiveAuditCycles{} cycles on a Cortex-M4, and in a DDS session the report and both checks added \HtenTxDiffPct{}\,\% to the traffic from publisher to consumer and \HtenConCpuPct{}\,\% to the consumer's processor time for one workload. The checks still do not cover queue order or aggregation, and the omission check trusts the counts that a writer declares. Closing those gaps needs evidence from inside the sender, which is our next step, together with the streaming form of the treatment check in the endpoint and a tested procedure for switching tables on a running system.

\clearpage


\section*{Supplementary material}

# Supplementary Material

Nurzaman Ahmed and Nadia Shakoor

TABLE I
Experiments of the main paper and their archive identifiers.

| Main paper | Archive | Trials |
| --- | --- | --- |
| Version mismatch, table faults, execution faults | H9 | 330 |
| Report check over fragmentation and reordering | H1 | 90 |
| Cost on a microcontroller | H5 | 150 |
| Cost in a DDS session | H10 | 60 |
| Omission reporting | H2 | 90 |
| Discovery traffic | H4 | 120 pairs |
| Actuator timing | H6 | 150 pairs |
| Link-tier estimate | H7 | 210 |
| Wire insertion | H8 | 150 |

TABLE II
Eight-byte band fingerprints of the two policy versions.

| Band | Version 1.0.0 | Version 1.1.0 |
| --- | --- | --- |
| C0 | `f6e64d44205761be` | same |
| C1 | `17f88227740711cd` | same |
| C2 | `4c529428b99acd94` | same |
| C3 | `60b59226a02f4031` | same |
| C4 | `9c7bfe92aeae064a` | same |
| C5 | `430947f513761887` | `65420db14415ea28` |
| C6 | `9f3be70169924c31` | same |
| C7 | `c58f82e66c136596` | same |

## I. Map of the experiments

The result archive holds ten hardware campaigns, H1 to H10, and the main paper reports nine of them. Table I maps each part of its evaluation to the identifier that the archive uses. Campaign H3 was a first form of the version-mismatch experiment. It used a weakened table that fails two rules of the offline checker, and it compared band fingerprints with one RxO profile applied to all topics. Campaign H9 repeats the experiment with two policies that pass the checker and with a separate alternative for each way of carrying agreement. The main paper draws no evidence from H3. Its records remain in the archive.

*Terms.* A trial is the unit that a campaign repeats and that its statistics resample. A pair (H4 and H6) is a trial of two phases run back to back, one with the mechanism and one without. An arm or a configuration is a setting under which trials repeat. A window (H7) is one 60-s radio recording, and a block (H9 and H10) holds one trial of every arm in random order.

## II. Version-mismatch and fault campaign (H9)

### *A. Apparatus and workload*

The publisher was a TS-7970 (Ubuntu 24.04, 32-bit ARM) running Fast DDS 2.11.2 natively. The consumer was a Jetson Nano running the same Fast DDS release in a container with host networking. The two hosts shared an isolated Ethernet link with no impairment and used DDS domain 89 over UDPv4, restricted to that link.

The publisher sent four streams with fixed descriptors $(C, T, N, K)$. They were C0 permits $(0, 9, 7, 3)$ and C1 commands $(1, 11, 7, 2)$ at 20 Hz with no payload, C3 telemetry $(3, 12, 3, 0)$ at 50 Hz with 256-byte payloads, and C5 bulk data $(5, 15, 0, 0)$ at 50 Hz with 8 192-byte payloads. Every fifth C5 sample had novelty 3. The scripted link tier was 7, 5, 4, and 2 for three seconds each, which gives 240, 240, 600, and 600 source samples on the four streams. Each stream had a reliable topic that kept all samples and a best-effort topic that kept the last 64. The test data type held the 15 bytes of report fields that the main paper lists. In a type with only those fields and a payload, the alignment rules of the DDS serialization pad them to 16 bytes. Campaign H10 measured the bytes on the wire (Section III). The test type also carried a timestamp, a stream index, and a run identifier that only the measurement used.

In one trial, the consumer started first. The publisher waited for the consumer's participant, settled for two seconds, published for 12 seconds, waited for acknowledgments, and left. The consumer ran its end-of-stream checks one second after it saw the publisher leave. Each side held one table for the whole trial, and no trial switched tables.

### *B. Policies and identifiers*

Both policy versions came from the Rust library and pass its offline checker. Version 1.1.0 differs from version 1.0.0 in 768 entries, all in band C5. On tiers 5 to 7, entries with coupling $K < 2$ keep one sample in two in place of one in four. Table II lists the eight-byte band fingerprints. The whole-policy identifiers $\rho$ begin `9d7dda1bfeb56da1` for version 1.0.0 and `241e32b0ee3363ca` for version 1.1.0.

The corrupted table is version 1.1.0 with two flipped bits. Entry 7 157, the C1 command entry at tier 5, changes from `0xc800` to `0xc000` and loses its extra copy. Entry 15 460, the C3 telemetry entry at tier 4, changes from `0x8380` to `0xc380` and becomes reliable. Each endpoint received its table and its identifiers as separate files, which is the separation that a table fault exploits.

The user-data announcement was 96 bytes. Bytes 0 to 31 held a whole-policy identifier computed over unseparated version fields, which earlier campaigns had used. Bytes 32 to 63 held the eight four-byte band fingerprints. Bytes 64 to 95 held the length-delimited identifier $\rho$ of the main paper. The

The authors are with the Donald Danforth Plant Science Center, 975 North Warson Road, St. Louis, MO 63132 USA (e-mail: nahmed@danforthcenter.org, nshakoor@danforthcenter.org).
Corresponding author: Nadia Shakoor.

TABLE III
ARMS OF CAMPAIGN H9.

| Arm | Says | Uses | Carrier | Fault in the sending code |
| --- | --- | --- | --- | --- |
| A1 | 1.1.0 | 1.1.0 | partition | none |
| A2 | 1.0.0 | 1.0.0 | partition | none |
| A3 | 1.0.0 | 1.0.0 | user data | none |
| A4 | 1.0.0 | 1.0.0 | $\rho$ in user data | none |
| A5 | 1.0.0 | 1.0.0 | none | none |
| A6 | 1.1.0 | 1.0.0 | partition | none |
| A7 | 1.1.0 | corrupted | partition | none |
| A8 | 1.1.0 | 1.1.0 | partition | sends one copy whatever $r$ is |
| A9 | 1.1.0 | 1.1.0 | partition | sends reliable-reported samples on the best-effort writer |
| A10 | 1.1.0 | 1.1.0 | partition | ignores the downsampling exponent |
| A11 | 1.1.0 | 1.1.0 | partition | drops every tenth carried sample without declaring it |

“Says” is the policy version whose identifiers the publisher announced. “Uses” is the table it classified with.

user-data arm compared the four-byte fingerprints and treated an equal first identifier as a shortcut for all bands. The whole-policy arm compared $\rho$.

### *C. Arms*

Table III defines the eleven arms. The consumer held the table and the identifiers of version 1.1.0 in every arm. In arms A8 to A11, every report still carried the table’s codeword.

### *D. Units of count*

A *source sample* is one that the application generated. A *carried sample* is a source sample that the publisher’s table admitted and kept, so the publisher sent it. A *copy* is one transmission of a carried sample, and a *received sample* is a carried sample of which at least one copy arrived. Every count of samples in the main paper is a count of distinct samples. Over the campaign, the publisher generated 554 400 source samples, carried 380 700, and sent 646 200 copies. The consumer received 340 890 samples in 579 390 copies. The other 39 810 carried samples went to no matched reader, in the arms where agreement refused their band.

A *violation* is one record at which a relation fails. A report, reliability, downsampling, or redundancy violation sits on the received sample itself, and a sample with too few copies counts once. An undeclared omission is a gap in the sequence numbers that differs from the declared count. The dropped samples never arrive, so the gap is counted and flagged at the next record that arrives on the stream. That record is a received sample or, for a gap at the end of a stream, the end record. In A11 every gap held one dropped sample, so the 3 450 omissions equal the number of dropped samples. Of them, 3 390 were flagged at a received sample and 60 at an end record. No record carried two kinds of violation in any trial. The 66 630 received samples with a violation are therefore the 10 800 report violations and the 55 890 treatment violations of all arms, less those 60, and the 274 260 received samples without a violation are the rest of the 340 890.

The redundancy test counts copies and ignores the copy index. The reliability test took the kind of the writer from endpoint discovery for every received copy. The consumer also runs two tests that no arm exercised with a fault. A carried sample must not report a shed, and its descriptor must name the band of its topic. Neither raised a flag.

### *E. Conditions fixed before the first counted trial*

We wrote the protocol, the trial plan of 30 blocks, the analysis script, and the runner before the first counted trial, after eleven commissioning runs that do not count. The archive holds their SHA-256 hashes together with the hashes of the endpoint source, both binaries, the container image, and the three tables. The runner verified those hashes each time it took the bench. The timestamps of the archive place that record before the start of the first counted trial, and the trials ran in the order of the plan.

The protocol names the outcomes that refute its claims.

- In any trial of A2 or A3, the consumer refuses band C0, C1, or C3, receives a C5 sample, or raises no refusal event for C5.
- For C0 or C1 in A2 or A3 against A1, the median delivery ratio is lower with the upper bound of the 95 % interval of the difference below $-0.01$, or the median p99 gap is higher with the lower bound of the interval above 25 ms.
- In any trial of any arm, a delivered sample whose report differs from the consumer’s entry goes unflagged, or a sample whose report equals the entry is flagged. Any refused band in A6 or A7 also refutes the premise that agreement cannot see a table fault.
- In any trial of any arm, a reliability, downsampling, redundancy, or omission violation goes unflagged, or a treatment flag is raised without one. Any report flag in A8 to A11 also refutes the premise that the report check cannot see an execution fault.

Arms A4 and A5 are descriptive.

A trial counted if both processes exited with status zero, both logs held their configuration and summary, the configuration equaled the plan, the publisher generated all source samples with no write failure, the consumer saw the publisher leave, and no sample of another trial arrived. A trial that failed one of these conditions was set aside and run again under the same name. In this campaign, no attempt failed them. No trial was set aside for its measured outcome.

### *F. Results by arm*

Table IV gives the samples received and the violations found in each arm. None of the refuting outcomes occurred. In A2 and A3, the lowest delivery ratio of C0 and C1 in any trial was 1.00 and 1.00. Against A1, the pre-specified difference in the median p99 gap with user data (A3) was $-1.32$ ms (95 % interval $-1.69$ to $-0.90$) for C0 and $-0.86$ ms ($-1.41$ to $-0.52$) for C1. The main paper gives the two differences for partition names (A2). Arm A5 adds 2 250 report violations to the 8 550 of the table-fault arms A6 and A7, which gives 10 800 over all arms. The streams used 19 distinct table entries

in every arm that delivered all four bands. In A5 and A6 they met 4 of the 768 changed entries, those of the two C5 descriptors at tiers 5 and 7, and in A7 both corrupted entries. In every trial, each reliable writer had its samples acknowledged before the publisher left. By kind, the treatment check detected 12 600 of 12 600 redundancy violations, 27 900 of 27 900 reliability violations, 11 940 of 11 940 downsampling violations, and 3 450 of 3 450 undeclared omissions.

In A10 the consumer received more C3 and C5 samples than in A1, because the publisher sent the samples that downsampling should have withheld. In A11 it received nine tenths of the carried samples. A5 and A6 received the same streams. In A5 the publisher announced the old version honestly and nothing compared it. In A6 the publisher announced the new version and used the old table.

## *G. Correction to one count*

After the campaign, a review of the analysis found one counting error. The frozen script counted the received samples without a violation by subtracting every violation identifier from the number of received samples. In arm A11, the last carried sample of streams C0 and C1 was among those that the publisher dropped, so the consumer flagged the omission at the end record. An end record is not a data sample, and the subtraction removed two samples too many in each of the 30 trials of that arm. The first count was 274 200, and the corrected count is 274 260, which is 60 more. We left the frozen script, the logs, and the per-trial analyses of the campaign as they were. A second version of the script, which differs in that one computation, produced the analyses that this paper uses, and the package records both counts for every trial. No detection count, no false-alarm count, and no decision on a refuting outcome changed. A third script, which shares no code with either version, recounted the campaign from the raw logs and reproduced every total of this section.

## *H. Analyses added after the campaign*

The protocol did not specify the four analyses of this subsection, and they changed no decision. First, the campaign ran in 30 blocks, and the frozen analysis resampled the trials of each arm separately. Pairing each mismatch trial with the reference trial of its block gives a median paired difference in the p99 gap of C0 of $-1.05$ ms (95 % interval $-1.43$ to $-0.59$) with partition names and $-1.38$ ms ($-1.75$ to $-1.10$) with user data. For C1 the values are $-0.81$ ms ($-1.28$ to $-0.59$) and $-0.94$ ms ($-1.30$ to $-0.49$). In no block did the p99 gap of a mismatch arm exceed that of the reference arm by more than 1.0 ms, and the largest p99 gap in any mismatch trial was 56.4 ms. Each p99 comes from the 239 gaps of one 12-s stream, so it lies between the fourth-largest and the third-largest gap of that trial. The frozen criterion can only refute the claim. These intervals, like those of the main paper, lie below zero, so they also exclude an increase of the gap at the 95 % level.

Second, a count of zero is not a rate of zero. The 300 trials that delivered samples had no false alarm, which bounds the share of such trials with a false alarm below 1.0 % at the 95 % level (exact binomial bound). The bound holds for this workload on an unimpaired link. In the same way, each of the six fault configurations was detected in full in all 30 of its trials, which shows that detection was repeatable and says nothing about faults that we did not inject.

Third, we replayed the recorded receipts through a streaming form of the redundancy and omission parts. The endpoint had kept one record for each carried sample, up to 600 for a stream, and had run both parts when the stream ended. The streaming form keeps one open record per stream. That record holds the newest sequence number, the copies counted so far, the reported codeword, and the time of the first copy. A receipt with a higher sequence number closes it. The form then tests the number of copies of the closed record, tests the gap against the count that the new record declares, and opens the new record. The end record closes the last one in the same way. The script `scripts/replay_h9_streaming.py` applied this rule to the receipts of all 330 trials in the order of the consumer's clock. It raised 16 050 flags, the same ones as the endpoint in every trial, and no receipt carried a sequence number below the open one. The rule needs the receipts of a stream in the order sent, across its reliable and its best-effort writer, with the copies and the end record. Of the 1 140 streams, 480 used both writers, every stream delivered its end record, and no receipt followed it. For redundancy flags, the delay from the first arrival of the open record to the deciding arrival had a median of 50 ms, a 99th percentile of 55 ms, and a maximum of 72 ms. For omission flags the values were 86, 165, and 804 ms, and they are upper bounds, because the omitted sample would have arrived after the open record. Either delay is the interval to the next carried sample of the stream, so a stream that the policy downsamples reports later. The replay shows what the rule does with these receipts on an unimpaired link that kept their order. It is no test of the rule in a running endpoint, and a path that reorders a stream would need a longer window. The delays are observations and no bound. A stream that falls silent, or one whose end record is lost, would leave its open record undecided for as long as the silence lasts.

Fourth, the two table faults of the bench do not show how the report check fares on other corruptions, so we enumerated every single-bit corruption of the publisher's table with the sending logic of the endpoint, without the bench. The script `scripts/enumerate_table_flips.py` first had to reproduce the bench. It gives the carried samples and the copies of the reference arm in each of its 30 trials, and 75 and 210 report failures per trial for the outdated and the corrupted table, as every trial of those two arms recorded. The table has 524 288 bits. The workload looks up 20 entries, of which 19 carry a delivered sample and one is shed by the policy, so 320 corruptions touch an entry that is looked up, which is 0.06 % of all. The report check flags 270 of them, each on every delivered sample that uses the entry. Under the other 50, no sample of the entry is delivered. Sixteen of these lie in the entry that the policy sheds in any case. The other 34 make the sender withhold samples that the policy admits, 19 by clearing the admission bit and 15 through a downsampling exponent that no sequence number of the trial passes. The sender declares these samples as withheld, so the treatment

TABLE IV
CAMPAIGN H9 BY ARM.

| Arm | Trials | C0 | C1 | C3 | C5 | Report check | Treatment check | False alarms |
|---|---|---|---|---|---|---|---|---|
| A1 | 30 | 240 | 240 | 487 | 195 | 0/0 | 0/0 | 0 |
| A2 | 30 | 240 | 240 | 487 | 0 | 0/0 | 0/0 | 0 |
| A3 | 30 | 240 | 240 | 487 | 0 | 0/0 | 0/0 | 0 |
| A4 | 30 | 0 | 0 | 0 | 0 | 0/0 | 0/0 | 0 |
| A5 | 30 | 240 | 240 | 487 | 120 | 2 250/2 250 | 0/0 | 0 |
| A6 | 30 | 240 | 240 | 487 | 120 | 2 250/2 250 | 0/0 | 0 |
| A7 | 30 | 240 | 240 | 487 | 195 | 6 300/6 300 | 0/0 | 0 |
| A8 | 30 | 240 | 240 | 487 | 195 | 0/0 | 12 600/12 600 | 0 |
| A9 | 30 | 240 | 240 | 487 | 195 | 0/0 | 27 900/27 900 | 0 |
| A10 | 30 | 240 | 240 | 600 | 480 | 0/0 | 11 940/11 940 | 0 |
| A11 | 30 | 216 | 216 | 439 | 176 | 0/0 | 3 450/3 450 | 0 |

Stream columns give the median number of distinct samples received per trial, with the range when trials differed. Check columns give violations detected over violations present, summed over the trials of the arm.

check stays silent as well, which is the open case that the scope table of the main paper lists. A corruption of any other entry changes no sample of this workload. It stays in the table until a sample uses it, and before then only a hash of the whole table finds it. This enumeration repeats the logic of the endpoint and is no run on the bench.

### *I. Limits fixed in advance*

The protocol lists these limits. The bench has one unimpaired link, so the omission and redundancy parts of the treatment check never met a path loss. Those two parts ran at the end of each stream. The queue band and aggregation are not executed and not checked, and the writer declares the withheld counts. We injected the faults in our own publisher, and the link tier is scripted. A refused band sends nothing to the consumer, so the campaign does not measure how bands share a link.

## III. COST CAMPAIGN (H10)

### *A. Design*

Campaign H10 measured what the report and the two receiver checks cost in a DDS session. It used the bench and the software of H9 and repeated the workload of arm A1, with policy version 1.1.0 on both sides, fingerprints in partition names, and no fault. Two builds of the H9 endpoint came from one source file. The first build is the endpoint of H9. The second build leaves the mechanism out at compile time. Its data type lacks the seven report fields, its publisher sends no end record, and its consumer loads no table, keeps no record of the samples, and runs no check. The publisher of the second build still loads the table, classifies every source sample, and applies the same treatment. Both builds therefore sent the same 2 062 copies in every trial, over the same topics, partitions, and QoS. In both builds we turned off the log line that the H9 endpoint wrote for each sample, because that logging would have hidden the cost of the mechanism. Each process still logged its configuration, its summary counters, and any flag.

### *B. Measurements and analysis*

Each trial gave three measures. The first is the traffic on the bench link in each direction, from the byte and packet counters of the publisher's interface, read before the consumer started and after it exited. It includes discovery, acknowledgments, and all protocol headers. The same counters on the consumer's host served as a cross-check. The idle link carried 0 bytes in 60 s. The second measure is the processor time of each process, user and system time together. The third is its peak resident memory. Each process read both from the operating system just before it exited.

We wrote the protocol, the plan, the runner, and the analysis script before the first counted trial, after four commissioning runs that do not count. The plan has 30 blocks, each with one trial of each build in random order. A trial counted if both processes exited with status zero, the publisher carried the expected samples in the expected number of copies with no write failure, the consumer received every copy with its payload and saw the publisher leave, both resource reports were present, and the counters of both hosts were read. No condition depends on a measured cost. For each measure, the analysis gives the median of each build and the median of the 30 differences within blocks, with a 95 % interval from 10 000 bootstrap resamples of the blocks. The campaign estimates a cost. It has no refuting outcome, and the protocol binds us to report every measure whatever its sign.

Two attempts were set aside and run again. In both, a control connection of the runner stalled and the output of the publisher was lost, so the attempt had no exit status for the publisher and did not count. After the fourth counted trial we changed how the runner opens its control connections and recorded the change as an amendment to the protocol. The endpoints, the plan, the conditions, and the analysis stayed as they were. No trial was set aside for its measured outcome.

### *C. Results*

All 60 trials of the plan counted, and no check raised a flag in any of them. The cost table of the main paper gives the medians and the differences.

*Bytes.* A serialized sample of the first build is 48 bytes long before its payload, and one of the second build is 36, because alignment absorbs 3 of the 15 bytes of fields. With 2 062 copies per trial, we expected about 24 744 more bytes toward the consumer, plus the four end records. The measured difference was 25 967 bytes (95 % interval 25 946 to 25 988)

in 6 more packets, which is 1 223 bytes above that figure. The counters of the consumer's host gave 25 963 bytes. Toward the publisher, the first build carried 330 bytes more (272 to 354) than the 73 026 bytes of the second.

*Processor time.* The consumer of the first build used 248 ms more (220 to 264) than the 2 056 ms of the second. A split that the protocol did not specify gives a median difference of 272 ms in user time and $-4$ ms in system time. For each copy, this consumer formats the identifier of the writer, finds the kind of that writer in its discovery records, looks up the table entry, and compares it with the report. For each carried sample it also stores a record, and it runs the copy and gap tests over the records when the stream ends. The campaign does not divide the time among these steps. The publisher's processor time differed by 15 ms ($-1$ to 22) of 2 983 ms, and the interval includes zero.

*Memory.* Peak resident memory differed by $-194$ kB ($-236$ to $-144$) of 98 558 kB at the publisher and by 292 kB (258 to 432) of 40 498 kB at the consumer. Both median differences are below 1 % of what the build without the mechanism already uses, so the middleware and its buffers set the memory of both processes.

### *D. Limits*

The campaign has one workload, one unimpaired wired link, one publisher, and one consumer, and a trial carries 12 s of traffic. Processor time and memory cover each whole process with its start, its discovery, and its exit, so the shares would differ in a longer session. The endpoint is a research harness. Its consumer keeps one record for each carried sample, as in H9. Both builds carry the fingerprints in partition names, so the campaign does not measure what those names cost at discovery.

## IV. Offline checker

The checker enumerates all 32 768 entries. It applies seven checks, of which the main paper describes the three that constrain policy content (P3, P4, and P7).

- P1. Classifying every input twice gives the same result.
- P2. The index arithmetic stays within the table for every input.
- P3. For adjacent bands, the entry of the more critical band is at least as strong in every field, or the entry of the less critical band sheds.
- P4. Every band has at least one admitting entry.
- P5. The validity encoding $2^T$ increases with $T$.
- P6. Every descriptor and tier selects exactly one entry.
- P7. Every entry with $C \leq 1$ or $K \geq 2$ admits, forbids aggregation, and has $d = 0$.

P1, P2, P5, and P6 guard the implementation of the table. They do not constrain the policy that an operator writes.

## V. Campaigns H1 to H8

### *A. Criteria and outcomes*

Table V states the question and the outcome of the five campaigns that the main paper summarizes in one paragraph. Each campaign fixed a criterion before it ran. Table VI quotes each criterion and states what the completed campaign supports. Section I discusses H3. Several outcomes support less than the criterion was meant to test, and the main paper claims only what the right column states.

### *B. Report check over the transport (H1)*

The Jetson sent 500 samples per trial at 20-ms intervals, and 50 seeded positions reported a wrong codeword, which was a shed, a random other codeword, or a change to one field. The writer sent every sample reliably, including those that reported a shed. The three conditions of 30 trials each were one datagram per sample, two fragments per sample, and a relay that delayed three of every four datagrams by 50 ms. Packet captures confirmed the fragments and 4 992 out-of-order arrivals, at least 150 in each reordered trial. The median time from the reader's take call to the verdict was 0.69, 0.81, and 0.70 ms in the three conditions, with p99 values of 1.07, 1.14, and 1.89 ms. Timing starts when the reader takes a sample, so it excludes transport and reassembly, and it includes a handoff to a separate checker process. The campaign tests the report check alone, and the treatment check did not exist when it ran.

### *C. Omission reporting (H2)*

A Jetson sent 5 MiB to a TS-7970 over a link shaped to 10 Mbit/s, in samples of 100, 500, or 1 000 bytes. The campaign has 90 trials, 30 for each sample size, and each trial ran four arms in random order. The arms were Zenoh [2] with drop-on-congestion, the same with its miss detector, Fast DDS with a reliable reader and a bounded writer history, and the DDS-PA declaration on Fast DDS. Both Fast DDS arms used non-blocking sockets, because with blocking sockets the writer slowed and omitted nothing. Table VII and Figure 1(a) give the results.

The Zenoh arm ran a pinned release in a configuration that drops on congestion, and its result reflects that documented setting [3]. In this configuration, Fast DDS reported every omission to the reader as a count and told the writer when it removed an unacknowledged sample. Other queue settings can behave differently. The DDS-PA writer declared the samples that could not enter its queue within 1 ms. Each admitted sample carried a two-byte codeword and a four-byte count for the preceding run of shed samples, and an end record closed the transfer. The reader returned an event on a reverse topic with the expected and reported codewords and the sample identities. That event has 29 bytes of fields. They are a kind, a first identifier, a count, 12 event bytes, and a timestamp.

Complete reports arrived in 90 of 92 attempts. In the other two, the reader stopped receiving before the transfer finished, and later declarations and the end record never arrived. We have not found the cause. Those two attempts were rerun under the campaign's exclusion rule, and the coverage of 100 % in Table VII applies to the completed attempts. The declaration scheme requires a constant descriptor and tier within each run, which the H2 streams satisfy. The first notification reached the producer after a median of 732 to 1 976 ms, against 7 to 63 ms

TABLE V
Questions and outcomes of the five further campaigns (at least 30 trials per configuration).

| Campaign | Trials | Question | Outcome |
|---|---|---|---|
| Omission reporting (H2) | 90 | Does a shed declaration tell the reader more than the stock loss notification on a congested 10-Mbit/s link? | Fast DDS already reported every lost sample as a count. The declaration added sample identities and the declared decision. It completed in 90 of 92 attempts and reached the producer after 732 to 1 976 ms, against 7 to 63 ms for the stock notification. |
| Discovery traffic (H4) | 120 pairs | Does a 64-byte policy digest in participant announcements reduce discovery traffic for 2 to 16 participants? | No reduction. The stock middleware still announced every endpoint. Endpoint matching at 16 participants took a median of 29.3 s with the digest and 31.8 s without, with overlapping intervals. |
| Actuator timing (H6) | 150 pairs | Does shedding C5 frames improve the delivery of relay commands at five loss rates, imposed whatever the load? | No. The median paired difference in missed commands was zero at every loss rate. A receiver watchdog signaled all 365 expired holds in both modes. |
| Link-tier estimate (H7) | 210 | Can a receiver detect a sender that overstates its link tier, on measured radio loss? | A 16-sample estimate flagged 149 of 150 scripted overstatements. It also flagged honest moving senders on a median of 21 % of steps. |
| Wire insertion (H8) | 150 | Do stock Fast DDS and Cyclone DDS [1] readers accept a descriptor submessage placed before the data? | No parse failure, and all 48 000 unfragmented samples arrived. With fragments, 7 of 3 000 samples were lost with insertion and 8 without. The test identifier is one that Fast DDS uses for its statistics messages. |

TABLE VI
Criteria of campaigns H1 to H8 and what each campaign supports.

| | “Claim is falsified if” | What the campaign supports |
|---|---|---|
| H1 | a correct sample raises a report failure, or a fault on an agreed band escapes | Neither occurred. All injected faults changed the reported codeword of a delivered sample. The campaign did not test execution. |
| H2 | the production stack already notifies pre-transport drops | Fast DDS did report the omissions, so the criterion was met for that arm. The DDS-PA declaration adds the declared decision and the sample identities, with two incomplete attempts. |
| H4 | measured $q_{\text{pol}}$ leaves $\rho_{\text{d}} q_{\text{pol}} < 64$ | The precondition of the traffic model held, and the predicted saving in total traffic did not appear. The stock middleware still sent endpoint QoS. |
| H5 | the coded table does not fit, or decode cost dominates the period | Neither occurred for the reference policy and the C0 and C1 subset. The campaign gives no bound on worst-case time and no minimum for storage. |
| H6 | a shed occurs on C0 or C1, or the actuator holds a stale command past its validity | No C0 or C1 sample was shed, and the watchdog signaled every expired hold. Both modes shared that watchdog, and the campaign did not measure the age of a command at its source. |
| H7 | a slow ramp evades detection indefinitely | A finite campaign cannot settle this criterion. We report detection counts and delays, and the false alarms on honest senders. |
| H8 | any stock reader drops or mis-parses the data submessage | No valid insertion caused a parse failure. The loss comparison in the fragmented case shows no difference and sets no equivalence margin. |

TABLE VII
Omission reporting (H2).

| Arm | Omitted (%) | Coverage (%) | Producer notice |
|---|---|---|---|
| Zenoh | 85 to 94 | 0 | none |
| Zenoh, detector | 87 to 94 | 25 to 93 | none |
| Fast DDS | 79 to 89 | 100 | loss count |
| DDS-PA | 31 to 48 | 100 | decision, identities |

Ranges span the medians of the three sample sizes, each with 30 completed trials. Coverage is the share of omitted samples that a consumer notification covered.

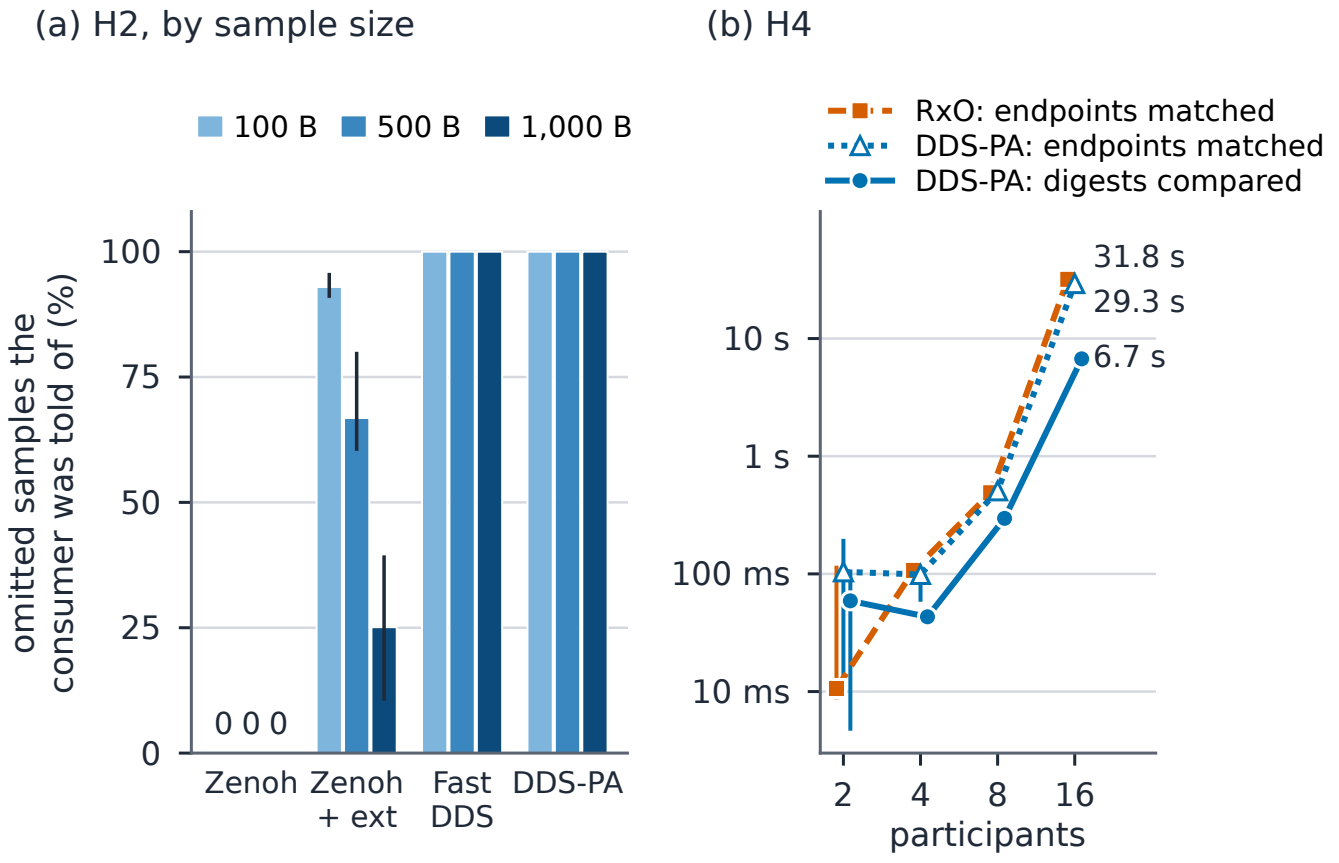


Fig. 1. (a) Omitted samples covered by consumer notifications in H2, by arm and payload size. (b) Time to digest comparison and to endpoint matching in H4. Medians and 95 % bootstrap intervals over 30 trials per configuration.

for Fast DDS, because the declaration waits for the next carried sample and a reverse event. The queue bounds and sending policies of the four arms differ, so their omitted shares do not rank the transports.

## *D. Discovery traffic (H4)*

We ran 30 paired trials for each of four domains with 2, 4, 8, or 16 participants and 8 to 512 endpoints. One phase used ordinary discovery, and the other added a 64-byte digest to participant announcements. Total discovery traffic did not fall, because Fast DDS still sent the QoS of every endpoint and participant announcements repeated the digest. At 16 participants, the comparison of digests finished after a median

of 6.7 s. Endpoint matching finished after 29.3 s with the digest and 31.8 s without, with overlapping intervals (Figure 1(b)). An early digest comparison is a different milestone from endpoint matching, and we did not measure the time to the first delivered sample. In the largest domain the TS-7970 also recorded a median of 152 000 receive-buffer errors, which limits what that configuration shows.

## *E. Cost on a microcontroller (H5)*

The device was an nRF52840 clocked at 64 MHz from its crystal. The firmware held the classification core of the library and the tables of policy version 1.0.0. We built it without the standard library, with rustc 1.86.0 at optimization level 3 and link-time optimization. Each of the 150 trials was one run after a reset with its own seed, 30 trials for each of five builds. A run timed 10 000 calls one by one with the debug cycle counter, on pseudo-random descriptors and tiers drawn from the seed, first with the instruction cache on and then with it off. Counts include the call and the return, less the one cycle that an empty timed region took. The timing loop ran from RAM, so only the measured function used the cache.

Flash in the table of the main paper is the size of the measured function and of its table, taken from the symbol table of the image. For the coded table of all bands, it is 92 bytes of code and the 24 672 bytes of the table. The build with the report check has 178 bytes of code, the same table, and one byte of state that is copied to RAM. RAM in that table is such static data, and the report check also used 16 bytes of stack. The harness, the runtime, and the result buffers are excluded.

Before the timed loop, every run called the measured function on all 32 768 inputs and hashed the outputs, and the hash equaled the host's. In the build with the report check, that pass also ran the check twice on each input. With the correct codeword it passed for all 32 768 inputs. With the lowest redundancy bit flipped it failed for all 32 768 and named the expected codeword. In the timed loop, a second draw from the seed flipped one of the 13 assigned codeword bits with probability 1 in 16. Over the 30 trials, 18 788 of the 300 000 reports carried such a flip, and the check flagged those and no others. At 50 samples per second, the median cost of the check alone is less than 0.01 % of the processor. The cycle counts are observed values on one board and one build, and they give no bound on the worst-case execution time.

## *F. Actuator timing (H6)*

Each of 150 pairs ran one phase that applied the DDS-PA policy and one that admitted all traffic, at one of five packet-delivery ratios, for 3 000 commands in total. The two phases of a pair shared a loss rate and drew fresh loss sequences. A packet filter dropped each datagram of the data port with a fixed probability, whatever the load. Shedding bulk frames therefore could not lower the loss that a command met, and the campaign does not test contention for a shared link. A controller drove a relay and held each command for at most 2 000 ms from its reception. A 20-kHz logic analyzer recorded the command pin and the relay contact. Table VIII gives the results.

TABLE VIII
ACTUATOR TIMING (H6) BY PACKET-DELIVERY RATIO (PDR).

| PDR | Acc. | Misses | Delay (ms) | C5 shed |
| --- | --- | --- | --- | --- |
| 1.0 | 1.00 | 0, 0 | – | 0, 0 |
| 0.9 | 0.92 | 1, 0 | 6.14 | 0, 0 |
| 0.7 | 0.69 | 18, 14 | 6.95 | 0, 0 |
| 0.5 | 0.51 | 60, 55 | 7.30 | 0, 0 |
| 0.3 | 0.30 | 110, 107 | 6.95 | 347, 0 |

Paired counts list the DDS-PA phase first. Acc. is the median share of datagrams accepted. Delay is the longest time from the expiry of the hold timer to a stable open contact.

The watchdog signaled all 365 expired holds, 189 in the DDS-PA phases and 176 in the others. The contact opened a median of 5.98 ms and at most 7.30 ms after expiry. The median paired difference in missed commands was zero at every delivery ratio, with intervals between $-1$ and 1. At the lowest ratio, the policy shed 347 C5 frames. The watchdog belongs to the controller and worked the same way in both modes. Its timer starts at reception, so the campaign says nothing about the age of a command at its source.

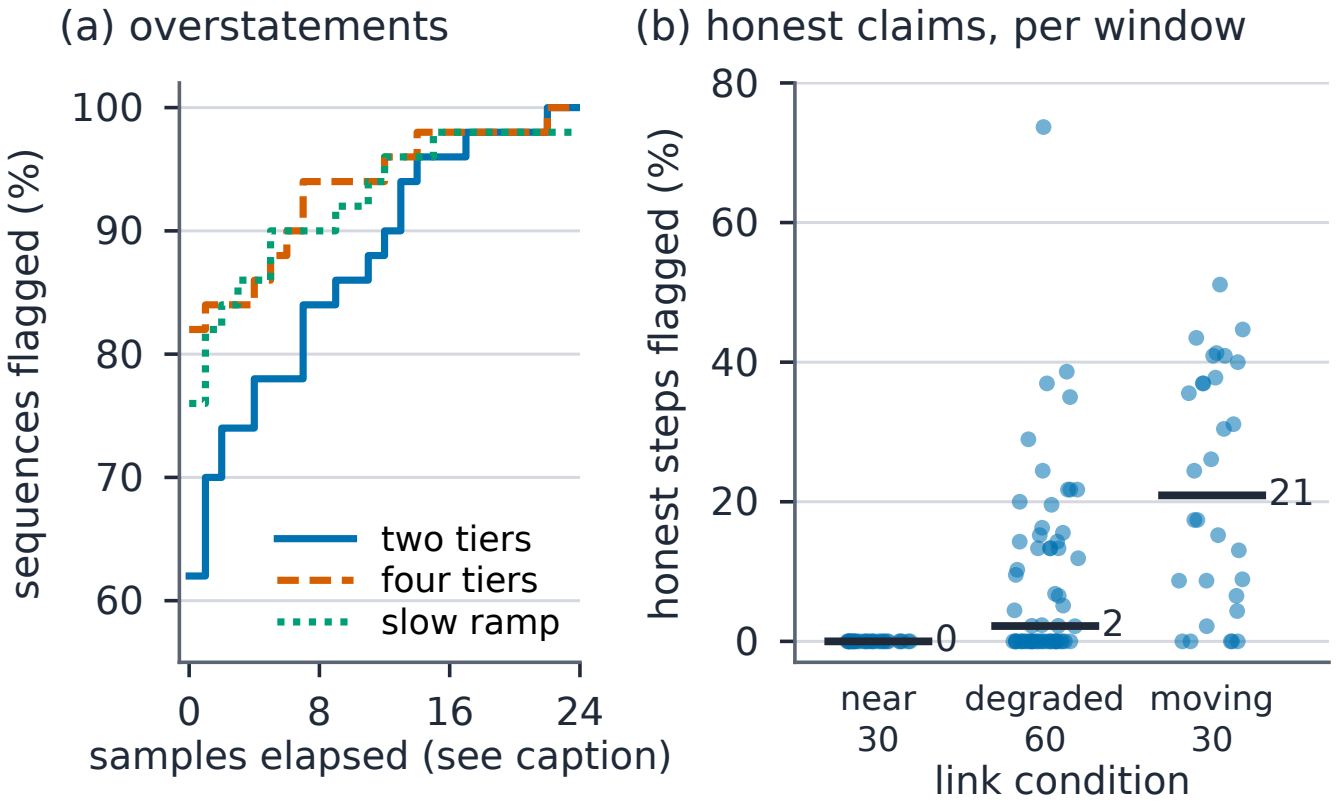


Fig. 2. Link-tier estimate (H7). (a) Share of the 50 sequences of each overstatement that the estimate had flagged, by samples since the first step at which a flag was possible. (b) False alarms per step for honest claims. Each point is one 60-s window, and bars are medians.

## *G. Link-tier estimate (H7)*

We recorded sequence gaps in 60-s Bluetooth Low Energy windows and applied scripted tier claims to them in analysis. The packets carried no claims. The 210 trials rest on 120 recorded windows. They are 30 near-range windows, 30 windows with a moving node, and 60 degraded windows. Ten degraded windows were at tier 6, where the protocol counts an overstatement as vacuous. Each of the other 50 served all three scripted overstatements, so those 150 trials share 50 recordings, and a trial there is one claim sequence applied to one recording. A receiver estimate over 16 samples flagged a claim that exceeded it by two tiers or more. Figure 2 shows the outcome.

The estimate flagged 50 of 50 two-tier overstatements, 50 of 50 four-tier overstatements, and 49 of 50 slow ramps, all within



\begin{thebibliography}{99}
\bibitem{alfuqaha}
A.~Al-Fuqaha, M.~Guizani, M.~Mohammadi, M.~Aledhari, and M.~Ayyash, ``Internet
of Things: A survey on enabling technologies, protocols, and applications,''
\emph{IEEE Communications Surveys \& Tutorials}, vol.~17, no.~4,
pp.~2347--2376, 2015. doi: 10.1109/COMST.2015.2444095.

\bibitem{zhangmw}
J.~Zhang, X.~Yu, S.~Ha, J.~Pe\~na Queralta, and T.~Westerlund, ``Comparison of
middlewares in edge-to-edge and edge-to-cloud communication for distributed
ROS~2 systems,'' \emph{Journal of Intelligent \& Robotic Systems}, vol.~110,
no.~4, Art. no. 162, Nov. 2024. doi: 10.1007/s10846-024-02187-z.

\bibitem{liuembodied}
Y.~Liu, W.~Chen, Y.~Bai, X.~Liang, G.~Li, W.~Gao, and L.~Lin, ``Aligning cyber
space with physical world: A comprehensive survey on embodied AI,''
\emph{IEEE/ASME Transactions on Mechatronics}, vol.~30, no.~6,
pp.~7253--7274, Dec. 2025. doi: 10.1109/TMECH.2025.3574943.

\bibitem{fogros}
J.~Ichnowski \emph{et~al.}, ``FogROS2: An adaptive platform for cloud and fog
robotics using ROS~2,'' in \emph{Proceedings of the IEEE International
Conference on Robotics and Automation (ICRA)}, London, U.K., May 2023,
pp.~5493--5500. doi: 10.1109/ICRA48891.2023.10161307.

\bibitem{kahraman}
\.{I}.~Kahraman, A.~K\"ose, M.~Koca, and E.~Anarim, ``Age of information in
Internet of Things: A survey,'' \emph{IEEE Internet of Things Journal},
vol.~11, no.~6, pp.~9896--9914, Mar. 2024. doi: 10.1109/JIOT.2023.3324879.

\bibitem{razzaque}
M.~A. Razzaque, M.~Milojevic-Jevric, A.~Palade, and S.~Clarke, ``Middleware
for Internet of Things: A survey,'' \emph{IEEE Internet of Things Journal},
vol.~3, no.~1, pp.~70--95, Feb. 2016. doi: 10.1109/JIOT.2015.2498900.

\bibitem{ngu}
A.~H. Ngu, M.~Gutierrez, V.~Metsis, S.~Nepal, and Q.~Z. Sheng, ``IoT
middleware: A survey on issues and enabling technologies,'' \emph{IEEE
Internet of Things Journal}, vol.~4, no.~1, pp.~1--20, Feb. 2017. doi:
10.1109/JIOT.2016.2615180.

\bibitem{eugster}
P.~Th. Eugster, P.~A. Felber, R.~Guerraoui, and A.-M. Kermarrec, ``The many faces
of publish/subscribe,'' \emph{ACM Computing Surveys}, vol.~35, no.~2,
pp.~114--131, Jun. 2003. doi: 10.1145/857076.857078.

\bibitem{macenski}
S.~Macenski, T.~Foote, B.~Gerkey, C.~Lalancette, and W.~Woodall, ``Robot
Operating System 2: Design, architecture, and uses in the wild,'' \emph{Science
Robotics}, vol.~7, no.~66, Art. no. eabm6074, May 2022. doi:
10.1126/scirobotics.abm6074.

\bibitem{gambo}
M.~L. Gambo, A.~Danasabe, B.~Almadani, F.~Aliyu, A.~Aliyu, and E.~Al-Nahari,
``A systematic literature review of DDS middleware in robotic systems,''
\emph{Robotics}, vol.~14, no.~5, Art. no. 63, May 2025. doi:
10.3390/robotics14050063.

\bibitem{omgdds}
Object Management Group, \emph{Data Distribution Service (DDS), Version 1.4},
OMG document formal/2015-04-10, Apr. 2015. [Online]. Available:
\url{https://www.omg.org/spec/DDS/1.4}

\bibitem{alaerjan}
A.~Alaerjan, ``Formalizing the semantics of DDS QoS policies for improved
communications in distributed smart grid applications,'' \emph{Electronics},
vol.~12, no.~10, Art. no. 2246, May 2023. doi: 10.3390/electronics12102246.

\bibitem{leeqos}
S.~Lee, J.~Kang, and K.-J. Park, ``Dependency chain analysis of ROS~2 DDS QoS
policies: From lifecycle tutorial to static validation,'' \emph{IEEE Internet of
Things Journal}, vol.~13, no.~22, pp.~52810--52824, Nov. 2026. doi:
10.1109/JIOT.2026.3728458.

\bibitem{desimone}
A.~De~Simone, G.~Turvani, and F.~Riente, ``Incremental firmware update
over-the-air for low-power IoT devices over LoRaWAN,'' \emph{Internet of
Things}, vol.~34, Art. no. 101772, Nov. 2025. doi: 10.1016/j.iot.2025.101772.

\bibitem{edgeopus}
V.~Bhosure and R.~K. Verma, ``Edge-OPUS: An edge-orchestrated peer-to-peer
firmware update system for decentralized IoT networks,'' \emph{IEEE Internet of
Things Journal}, early access, 2026. doi: 10.1109/JIOT.2026.3750113.

\bibitem{ddssec}
Object Management Group, \emph{DDS Security, Version 1.1}, OMG document
formal/2018-04-01, Jul. 2018. [Online]. Available:
\url{https://www.omg.org/spec/DDS-SECURITY/1.1}

\bibitem{sera}
J.~Kang, S.~Kang, E.~Kim, J.~Park, K.~Kim, and D.~Kwon, ``SERA: Secure Micro
XRCE-DDS establishment with remote attestation for micro-ROS,'' \emph{IEEE
Access}, vol.~14, pp.~12028--12042, 2026. doi: 10.1109/ACCESS.2026.3655366.

\bibitem{caldas}
R.~Caldas, J.~A. Pi\~nera Garc\'ia, M.~Schiopu, P.~Pelliccione, G.~Rodrigues,
and T.~Berger, ``Runtime verification and field-based testing for ROS-based
robotic systems,'' \emph{IEEE Transactions on Software Engineering}, vol.~50,
no.~10, pp.~2544--2567, Oct. 2024. doi: 10.1109/TSE.2024.3444697.

\bibitem{rosmontwo}
M.~Ghaffari Saadat, A.~Ferrando, L.~A. Dennis, and M.~Fisher, ``ROSMonitoring
2.0: Extending ROS runtime verification to services and ordered topics,''
\emph{Electronic Proceedings in Theoretical Computer Science}, vol.~411,
pp.~38--55, Nov. 2024. doi: 10.4204/EPTCS.411.3.

\bibitem{fips180}
National Institute of Standards and Technology, \emph{Secure Hash Standard
(SHS)}, FIPS PUB 180-4, Aug. 2015. doi: 10.6028/NIST.FIPS.180-4.

\bibitem{fastdds}
eProsima, \emph{Fast DDS}, ver.~2.11.2, Aug. 2023. [Online]. Available:
\url{https://github.com/eProsima/Fast-DDS}

\bibitem{rtps}
Object Management Group, \emph{The Real-time Publish-Subscribe Protocol DDS
Interoperability Wire Protocol (DDSI-RTPS) Specification, Version 2.5}, OMG
document formal/2022-04-01, Apr. 2022. [Online]. Available:
\url{https://www.omg.org/spec/DDSI-RTPS/2.5}

\bibitem{tuf}
J.~Samuel, N.~Mathewson, J.~Cappos, and R.~Dingledine, ``Survivable key
compromise in software update systems,'' in \emph{Proceedings of the 17th ACM
Conference on Computer and Communications Security (CCS)}, Chicago, IL, USA,
Oct. 2010, pp.~61--72. doi: 10.1145/1866307.1866315.

\bibitem{xtypes}
Object Management Group, \emph{Extensible and Dynamic Topic Types for DDS,
Version 1.3}, OMG document formal/2020-02-04, Feb. 2020.
[Online]. Available: \url{https://www.omg.org/spec/DDS-XTypes/1.3}

\bibitem{mqtt}
OASIS, \emph{MQTT Version 5.0}, A.~Banks, E.~Briggs, K.~Borgendale, and
R.~Gupta, Eds., OASIS Standard, Mar. 2019. [Online]. Available:
\url{https://docs.oasis-open.org/mqtt/mqtt/v5.0/os/mqtt-v5.0-os.html}

\bibitem{zenoh}
Eclipse Foundation, \emph{Eclipse Zenoh}, ver.~1.10.0, 2026. [Online].
Available: \url{https://github.com/eclipse-zenoh/zenoh}

\bibitem{saifquic}
D.~Saif and A.~Matrawy, ``An experimental investigation of tuning QUIC-based
publish--subscribe architectures in IoT,'' \emph{IEEE Internet of Things
Journal}, vol.~11, no.~3, pp.~4924--4933, Feb. 2024. doi:
10.1109/JIOT.2023.3302160.

\bibitem{microros}
K.~Belsare \emph{et~al.}, ``Micro-ROS,'' in \emph{Robot Operating System (ROS):
The Complete Reference (Volume~7)}, Studies in Computational Intelligence,
Springer, 2023, pp.~3--55. doi: 10.1007/978-3-031-09062-2\_2.

\bibitem{wqtt}
Y.~C. Han, ``WebSocket Queuing Telemetry Transport (WQTT) for
publish--subscribe communication on resource-constrained microcontrollers,''
\emph{IEEE Internet of Things Journal}, vol.~13, no.~16, pp.~36990--36999,
Aug. 2026. doi: 10.1109/JIOT.2026.3702969.

\bibitem{ingles}
J.~F. Ingl\'es-Romero, A.~Romero-Garc\'es, C.~Vicente-Chicote, and J.~Mart\'inez,
``A model-driven approach to enable adaptive QoS in DDS-based middleware,''
\emph{IEEE Transactions on Emerging Topics in Computational Intelligence},
vol.~1, no.~3, pp.~176--187, Jun. 2017. doi: 10.1109/TETCI.2017.2669187.

\bibitem{rfc2474}
K.~Nichols, S.~Blake, F.~Baker, and D.~Black, ``Definition of the Differentiated
Services field (DS field) in the IPv4 and IPv6 headers,'' RFC 2474, Dec. 1998.
doi: 10.17487/RFC2474.

\bibitem{rv}
E.~Bartocci, Y.~Falcone, A.~Francalanza, and G.~Reger, ``Introduction to runtime
verification,'' in \emph{Lectures on Runtime Verification}, E.~Bartocci and
Y.~Falcone, Eds., LNCS vol.~10457, Springer, 2018, pp.~1--33. doi:
10.1007/978-3-319-75632-5\_1.

\bibitem{lirv}
Q.~Li, Y.~Li, X.~Mao, T.~Wang, and T.~Li, ``A framework for runtime safety of
industrial control systems through runtime verification,'' \emph{IEEE Internet
of Things Journal}, vol.~12, no.~11, pp.~15587--15599, Jun. 2025. doi:
10.1109/JIOT.2025.3529887.

\bibitem{merkle}
R.~C. Merkle, ``A digital signature based on a conventional encryption
function,'' in \emph{Advances in Cryptology (CRYPTO~'87)}, LNCS vol.~293,
Springer, 1988, pp.~369--378. doi: 10.1007/3-540-48184-2\_32.

\end{thebibliography}
\end{document}